\documentclass[twocolumn]{aastex631} 

\usepackage{amsmath}
\usepackage{color}
\usepackage{empheq}
\usepackage{threeparttable}

\def\gsim{\mathrel{\rlap{\lower 4pt \hbox{\hskip 1pt $\sim$}}\raise 1pt
\hbox {$>$}}}
\def\lsim{\mathrel{\rlap{\lower 4pt \hbox{\hskip 1pt $\sim$}}\raise 1pt
\hbox {$<$}}}

\begin{document}

\title{
Wolf-Rayet progenitors: Shock-Powered Precursors of Type Ibn Supernovae
}

\correspondingauthor{Yusuke Inoue}
\email{yusuke@kusastro.kyoto-u.ac.jp}

\author[0009-0004-3148-0462]{Yusuke Inoue}
\author[0000-0003-2611-7269]{Keiichi Maeda}
\affiliation{Department of Astronomy, Kyoto University, Kitashirakawa-Oiwake-cho, Sakyo-ku, Kyoto, 606-8502. Japan}

\begin{abstract}

Prior to their core-collapse explosions, some progenitors of Type Ibn supernovae (SNe Ibn) interacting with helium-rich circumstellar material (CSM) exhibit luminous optical outbursts, known as ``precursors", whose physical origin remains uncertain.
In the present study, we develop a shock-powered model for the precursor emission produced by the collision between mass eruption from massive stars and pre-existing CSM, analogous to SN-CSM interaction.
Our emission model successfully reproduces the observed precursors of SNe 2006jc, 2019uo, 2021foa, 2022pda and 2025kzr with eruptive ejecta velocity of $\gtrsim 1000~\rm km~s^{-1}$.
We further conduct numerical simulations of stellar eruptions by injecting an arbitrary energy into the stellar envelope.
We find that the ejecta mass and the kinetic energy follow a progenitor-dependent relation between the ejecta mass and kinetic energy, with the characteristic ejecta velocity approximately set by the surface escape velocity of the progenitor.
Consequently, the high ejecta velocities of several $1000~{\rm km~s^{-1}}$ inferred for the observed precursors are reproduced, within our model framework, only by compact Wolf--Rayet (W-R) progenitors with $M_{\rm ZAMS}\gtrsim25~M_{\odot}$.
We therefore conclude that at least a fraction of SNe Ibn arise from massive W-R stars.
The implications of these progenitor constraints for the core-collapse explosion mechanisms of SNe Ibn are also discussed.

\end{abstract}


\section{Introduction} \label{sec:intro}
Some core-collapse (CC) supernovae (SNe) exhibit signs of interaction between the SN ejecta and circumstellar matter (CSM), which implies violent mass-loss episodes in their progenitors shortly before CC \citep[e.g.,][for reviews]{2012ARA&A..50..107L,2014ARA&A..52..487S,2017hsn..book..403S}.
The mass-loss mechanisms remain unclear, and whether they arise from single-star instabilities \citep[e.g.,][]{2012MNRAS.423L..92Q} or binary interactions \citep[e.g.,][]{2012ApJ...752L...2C} is a subject of active debate.
\par
Direct detection of the violent pre-supernova stellar activity, that creates the CSM later inffered through SN observations, would provide a major breakthrough in our understanding of these unresolved problems.
The first such observation was made in 2004 for the progenitor of a type Ibn supernova (SN Ibn), a class primarily powered by collision between SN ejecta and He-rich CSM \citep[e.g.,][]{2007ApJ...657L.105F,2008MNRAS.389..113P}.
Two years prior to the CC explosion of the prototypical SN Ibn 2006jc interacting with He/C/O-rich CSM \citep[e.g.,][]{2008MNRAS.389..113P,2009ApJ...692..546S,2025ApJ...980...86I}, a faint transient \citep[-14 abs. mag in the $R$-band; known as SN-precursors; e.g.,][]{2007Natur.447..829P} lasting for $\sim10~\rm days$ was detected. This precursor was interpreted as a signature of violent stellar activity in the final evolutionary stages of the progenitor.
Thanks to recent high-cadenece surveys, such as the Asteroid Terrestrialimpact Last Alert System (ATLAS) and Zwicky Transient Facility (ZTF) \citep[][]{2018PASP..130f4505T,2019PASP..131a8002B}, there are mounting evidences that many types of supernovae exhibit precursor emissions \citep[e.g.,][]{2007Natur.447..829P,2013MNRAS.433.1312F,2019ApJ...887..169H,2023ApJ...952L..23K,2024MNRAS.52711970A}.

\par
\begin{figure}[t]
    \centering
    \includegraphics[keepaspectratio, scale=0.36]{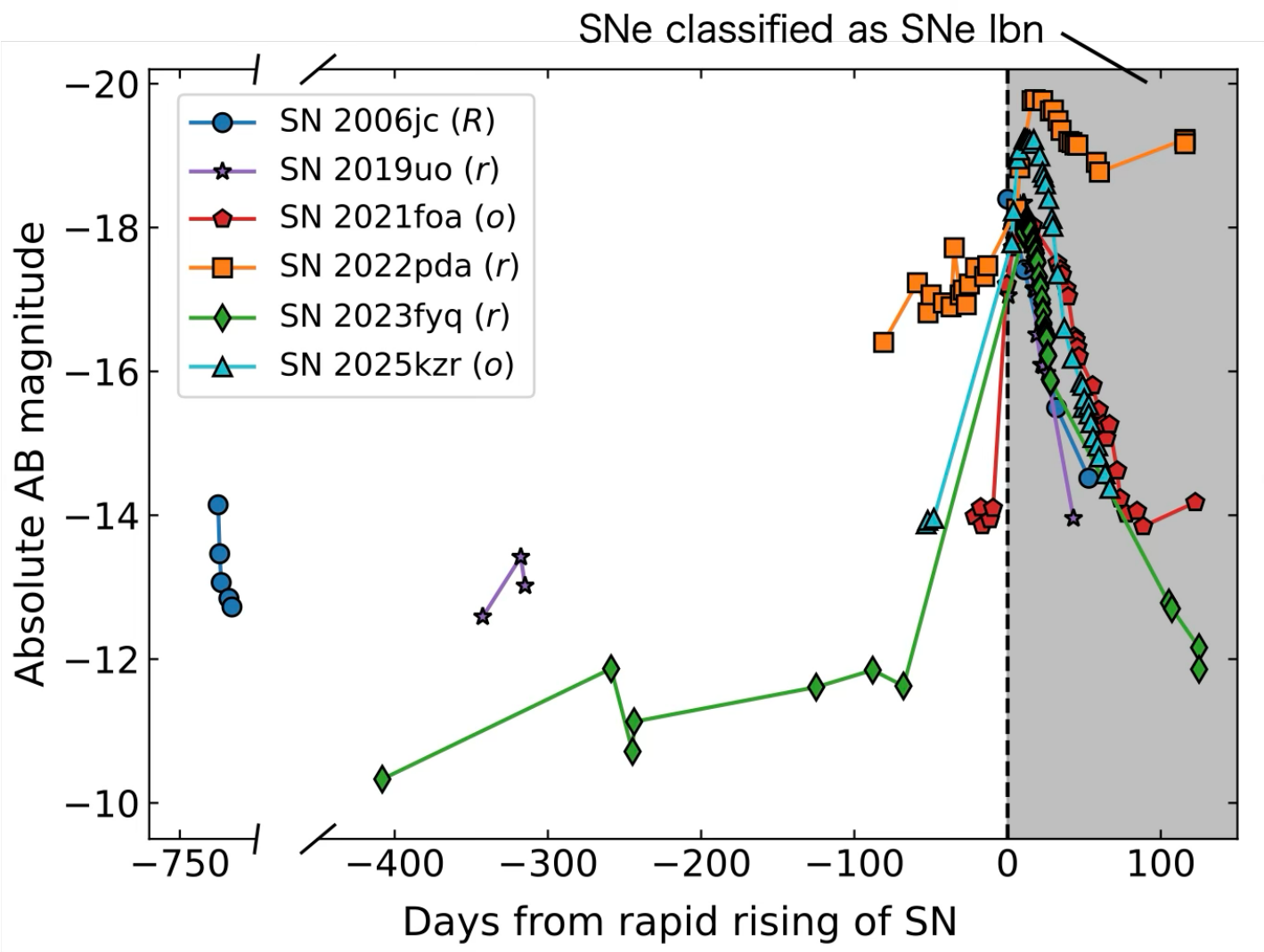}
        \caption{Light curves of SNe Ibn and their precursors.
        Data are taken from \citet{2007Natur.447..829P}, \citet{2020ApJ...889..170G},
        \citet{2024ApJ...977..152F},
        \citet{2021ApJ...907...99S}, archival data of ZTF (see Appendix \ref{app:sec:sn2022pda}), \citet{2024ApJ...977..254D}, and \citet{2026A&A...714A..86D}.
        Photometric bands are indicated in the legend.
        \label{fig:Ibn_precursor}}
\end{figure}

Many SNe Ib/c are thought to arise from the CC of stars with initial masses of $\lesssim 20~M_{\odot}$ whose hydrogen envelopes have been stripped by binary interaction \citep[e.g.,][]{2013MNRAS.436..774E,2016MNRAS.457..328L,2018A&A...609A.136T}. On the other hand, the progenitor population of SNe Ibn may differ, as suggested by their low inferred $^{56}$Ni masses \citep[][]{2016ApJ...824..100M,2022ApJ...927...25M} and host environments \citep[][]{2026arXiv261027931K}. Proposed progenitors of SNe Ibn include massive Wolf--Rayet (W-R) stars \citep[e.g.,][]{2007Natur.447..829P} and low-mass He stars \citep[e.g.,][]{2022A&A...658A.130D}. Nevertheless, the progenitor masses and evolutionary pathways of SNe Ibn remain uncertain. Any progenitor scenario must account for the presence of dense, hydrogen-poor CSM at the time of explosion.
\citet{2024ApJ...961...67T} demonstrated that eruptions from stripped stars can produce CSM properties consistent with those inferred for SNe Ibn and reproduce the basic properties of their SN LCs.
However, since the emission from the eruption itself is powered by the thermal energy deposited by the eruption (hereafter, `pure-eruption'), the emission duration for the stripped-envelope progenitors of SNe Ibn is limited by the short dynamical timescale of the He or C/O envelope, say $\sim1000~\rm s$ \citep[][]{2020A&A...635A.127K,2024ApJ...961...67T}.
Consequently, the duration of $\sim10~\rm days$ as seen in the SN 2006jc precursor can not be explained by the pure-eruption scenario \citep[e.g.,][]{2020A&A...635A.127K,2024ApJ...961...67T}.
Other SN Ibn precursors reported to date, such as those of SNe 2019uo \citep[][]{2020ApJ...889..170G,2021ApJ...907...99S}, 2021foa \citep[][]{2022A&A...662L..10R,2024ApJ...977..152F,2025MNRAS.537.2898G}, 2022pda \citep[][]{2022TNSAN.198....1F,2026A&A...708A.270F}, 2023fyq \citep[][]{2024A&A...684L..18B,2024ApJ...977..254D}, 2025kzr \citep[][]{2026A&A...714A..86D}, also exhibit long durations of $\gsim10~\rm days$ (see Fig. \ref{fig:Ibn_precursor}).

\par
A more probable scenario for reproducing these longer timescales is the ``shock-powered transient scenario", in which the mass eruption collides with pre-existing CSM. 
The interaction efficiently converts the kinetic energy of the ejecta into radiation, allowing luminous emission to persist on a timescale longer than the stellar dynamical timescale.
In this study, we present multi-color light-curve (LC) modeling of the shock-powered transient scenario, and investigate the eruption mechanisms and the nature of SN Ibn progenitors.
\par
This paper is structured as follows.
We describe our models for the shock-powered transient scenario in Section \ref{sec:external_shock_model} and present their general properties in Section \ref{sec:general}.
In Section \ref{sec:application}, we constrain the eruption properties by comparing our models with observed SN Ibn precursors.
In Section \ref{sec:chips}, we also conduct radiative hydrodynamical simulations to explore mass eruptions from hydrogen-poor stars and discuss the implications for their progenitors.
Section \ref{sec:progenitor} provides a discussion on such as eruption mechanisms and their CC explosion scenarios.
Finally, our findings are summarized in Section \ref{sec:summary}, and notations for physical constants are shown in Section \ref{sec:phyconst}.
Note that all AB system is adopted for all magnitudes in this study.
\par

\section{External shock scenario}\label{sec:external_shock_model}
As the origin of optically bright precursors of SNe Ibn, we consider the shock-powered transient scenario, folowing eruptive ejection of materials from the stellar surface (hereafter the eupriton ejecta).
In this section, omitting the recombination power and the initial thermal energy of the ejecta created by the eruption, we model precursors powered solely by the dissipation of the eruption ejecta's kinetic energy. Under this assumption, the precursor emission properties are entirely determined by the properties of the eruption ejecta and the CSM.
    \subsection{Eruption-CSM interaction}\label{subsec:interaction}
    SNe Ibn generally show a very rapid decay in their LCs \citep[][]{2017ApJ...836..158H}, and it has been suggested that the mass-loss rates of their progenitors increase as they approach CC through LC models \citep{2022ApJ...927...25M}. 
    Indeed, such a CSM distribution might be created and affected by suscessive eruptions, and thus the exact CSM density profile at the time of the precursor eruption is highly uncertain.
    In the present work, without specifying its exact origin, we assume a steady wind-like density profile for the pre-existing CSM as follows:
    \begin{equation}\label{eq:csm}
        \rho_{\rm CSM}=\frac{\dot{M}_{\rm loss}}{4\pi v_{\rm CSM}r^2}=Dr^{-2}~\rm g~cm^{-3},
    \end{equation}
    where $D$ is the density scale parameter defined as $D=\frac{\dot{M}_{\rm loss}}{4\pi v_{\rm CSM}}$, using mass-loss rate ($\dot{M}_{\rm loss}$) and CSM velocity ($v_{\rm CSM}$).
    For instance, a combination of $v_{\rm CSM}=1000~\rm km~s^{-1}$ and $D=10^{13}$ g~cm$^{-1}$ corresponds to $\dot{M}_{\rm loss}\simeq10^{-5} M_\odot$ yr$^{-1}$, representing characteristic of Wolf-Rayet (W-R) star winds \citep[e.g.,][]{2008ApJ...687.1208T,2009MNRAS.400..866C,2017hsn..book..403S}. Instead, increasing the density scale to $D=10^{17}$ g~cm$^{-1}$ corresponds to $1~M_{\odot}~\rm yr^{-1}$ (for $v_{\rm CSM} = 1000$ km s$^{-1}$) and the characteristic dense environments 
    of SNe Ibn \citep[see Appendix \ref{app:subsec:csmmass} and e.g.,][]{2022ApJ...927...25M,2025ApJ...980...86I}. \par
    The eruption ejecta are characterized by the ejecta mass ($m_{\rm ej}$), kinetic energy ($E_{\rm kin}$) and ejecta density profile ($\rho_{\rm ej}$).
    Assuming the unbound component of the stellar eruption homologously expands, the radial density profile follows $\rho_{\rm ej}\propto r^{-9}$ \citep[e.g.,][]{2023PASJ...75L..19T}. 
    Thus, at a given time ($t$) since the eruption, $\rho_{\rm ej}$ in the ejecta velocity space ($v_{\rm ej}$) is given by:
    \begin{equation}\label{eq:ejecta}
        \rho_{\rm ej}(v_{\rm ej},t)=\left(\frac{32E_{\rm ej}^3}{9\pi m_{\rm ej}^2} \right)t^{-3}v_{\rm ej}^{-9}~~~(v_{\rm ej}\ge v_{\rm min}),
    \end{equation}
    where $v_{\rm min}=\sqrt{\frac{4E_{\rm ej}}{3m_{\rm ej}}}$. 
    \par
    Due to the collision with the CSM, the kinetic energy of the eruption ejecta is dissipated, and the resulting thermal energy is deposited into the shocked shell.
    Adopting the thin-shell approximation \citep[e.g.,][]{1982ApJ...259..302C}, the equation of motion (EOM) of the shocked shell is described as:
    \begin{equation}\label{eq:eom}
        M_{\rm sh}\frac{dv_{\rm sh}}{dt}=\dot{M}_{\rm ej,sh}\left(\frac{r_{\rm sh}}{t}-v_{\rm sh}\right)-\dot{M}_{\rm CSM,sh}v_{\rm sh},
    \end{equation}
    where $M_{\rm sh}$, $v_{\rm sh}$, $M_{\rm ej,sh}$ and $M_{\rm CSM,sh}$ are the mass of the shocked shell, the velocity of the shocked shell, the ejecta mass merged into the shocked shell from behind, and the CSM mass swept up by the shocked shell, respectively.
    To reduce the number of the parameters, we neglect the velocity of the unshocked CSM; given the eruptive nature of the mass ejection considered here, we expect that the eruption ejecta are substantially faster than the exsiting CSM.
    The masses are given by:
    \begin{align}
        &M_{\rm sh}(t)=M_{\rm ej,sh}(t)+M_{\rm CSM,sh}(t),\\
        &M_{\rm ej,sh}(t)=\int^{\infty}_{\max{[r_{\rm sh}/t,~v_{\rm min}]}} 4\pi v_{\rm ej}^2t^3 \rho_{\rm ej}  dv_{\rm ej},\\
        &M_{\rm CSM,sh}(t)=\int_{0}^{r_{\rm sh}}4\pi r^2 \rho_{\rm CSM}dr,
    \end{align}
    where the position of the shocked shell $r_{\rm sh}$ is given by $\int v_{\rm sh}dt$.\par
    Following the temporal evolution dictated by the EOM, the disspation rate of kinetic energy is:
    \begin{equation}\label{eq:dekindt}
        \frac{dE_{\rm kin}}{dt}=\frac{d}{dt}\left(\frac{1}{2}M_{\rm sh}v_{\rm sh}^2\right)-\frac{1}{2}\dot{M}_{\rm ej,sh}\left(\frac{r_{\rm sh}}{t}\right)^2.
    \end{equation}
    This dissipated energy is subsequently deposited into shocked shell as thermal energy.

    \subsection{Arnett model for the shocked shell}\label{subsec:Arnett}
    We construct a one-zone `Arnett-like' model to calculate the temporal evolution of the thermal energy in the shocked shell and the resulting radiation \citep[][]{1980ApJ...237..541A,1982ApJ...253..785A,2012ApJ...746..121C}.
    The dissipated kinetic energy (eq. \ref{eq:dekindt}) acts as the heating source term.
    The ordinary differential equation governing the thermal energy evolution is\footnote{
    Eq. \ref{eq:arnett} implicitly assumes radiation-matter coupling. Following \citet{2010ApJ...725..904N}, in the phase of interest, we confirmed that photons generated in the shocked shell can be fully thermarized, owing to the dense CSM and the compact size of the system.}
    \begin{equation}\label{eq:arnett}
        \frac{dE_{\rm th}}{dt}=-\frac{E_{\rm th}}{t_{\rm dyn}}-\frac{E_{\rm th}}{t_{\rm dif}}+H(t),
    \end{equation}
    where the first, second, and third terms represent the adiabatic cooling, the radiative loss, and the shock heating, repectively.
    \par
    The dynamical timescale ($t_{\rm dyn}$) and the diffusion timescale ($t_{\rm  dif}$) of the shocked shell\footnote{Strictly speaking, calculating $t_{\rm dif}$ requires the detailed opacity profile described in Section \ref{subsec:photosphere}. Nevertheless, since the ionized region near the shock front dominates $t_{\rm dif}$, adopting $\kappa_{\rm T}$ for opacity in eq. \ref{eq:diffusion_time} is a good approximation.} are given by:
    \begin{align}
         t_{\rm dyn}&=\frac{r_{\rm sh}}{v_{\rm sh}},\label{eq:dynamical_time}\\
        t_{\rm dif}&=\frac{\kappa_{\rm T} \rho_{\rm CSM}(r_{\rm sh}) r_{\rm sh}^2}{c} +\frac{\kappa_{\rm T}\rho_{\rm sh}f_{\rm sh}^2 r_{\rm sh}^2}{c},
        \label{eq:diffusion_time}
    \end{align}
    where $\kappa_{\rm T}=0.2~\rm cm^2~g^{-1}$, $\rho_{\rm sh} =\frac{M_{\rm sh}}{4\pi f_{\rm sh}r_{\rm sh}^3}$, and $f_{\rm sh}=0.3$ are the Thomson opacity of hydrogen-poor matter, the density of shocked shell, and the relative thickness of the shocked shell region \citep[][]{1982ApJ...258..790C}.
    The ushocked CSM is considered in the diffusion time of eq. \ref{eq:diffusion_time}, even though the original Arnett model considers only the difffusion time within the expanding material (i.e., the shocked shell). This is because the photons that can not quickly diffuse through the dense CSM are captured by shocked shell again. 
    Note that the effects of the first term in eq. \ref{eq:arnett} on dynamics of the shocked shell are not taken into account; while it can contribute to the expansion of the shocked shell and change the shell thickness, omitting these effects can still serve as a good first approximation.
    \par
    The second term in eq. \ref{eq:arnett} gives the bolometric luminosity ($L$):
    \begin{align}
        L=\frac{E_{\rm th}}{t_{\rm dif}}. \label{eq:lum_diff}
    \end{align}
    The heating source term is given by:
    \begin{equation}\label{eq:heating_source}
        H(t)=-\frac{dE_{\rm kin}}{dt}.
    \end{equation}
    We solve eq. \ref{eq:arnett} with $E_{\rm th}=0$ as the initial condition, and obtain the bolometric LC.

    \begin{figure}[t]
        \centering
        \includegraphics[keepaspectratio, scale=0.6]{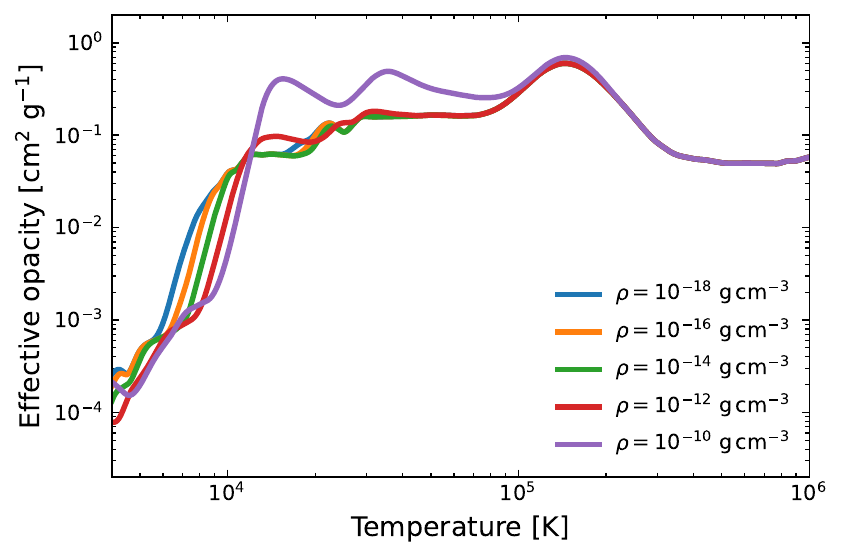}
            \caption{Effective opacity ($\kappa_{\rm eff}$) using the opacity model presented by \citet{2024OJAp....7E..82T}, adopting $X_{\rm H}=0.00$, $Y_{\rm He}=0.98$, and $Z=0.02$, with the metal abundances following the solar abundance pattern. 
            The legends indicate gas densities.
            \label{fig:opacity}}
    \end{figure}

    \subsection{Formation of The Photosphere}\label{subsec:photosphere}
    The photospheric radius ($R_{\rm ph}$) and temperature ($T_{\rm ph}$), which are used to compute multi-color LCs, are determined based on the radial opacity profile above the interaction region.
    Assuming equilibrium between radiative heating and radiative cooling, the radial temperature profile is described as follows:
    \begin{equation}\label{eq:temperature}
        T (r)
        =\left(\frac{L}{16\pi \sigma_{\rm SB} r^2 }\right)^{\frac{1}{4}}, 
    \end{equation}
    where the luminosity is given by eq.~\ref{eq:lum_diff}. Using this temperature profile, we detemine the radial opacity profile with the effective opacity of H-poor material given by \citet{2024OJAp....7E..82T} (Fig. \ref{fig:opacity}), where $\kappa_{\rm scat}$ and $\kappa_{\rm abs}$ denote the scattering and absorption opacities, respectively.
    \par
    Immediately after the onset of the shock energy dissipation, the photosphere is located within the unshocked CSM, because of the large optical depth within the CSM due to small $r_{\rm sh}$ and high $L$.
    In this phase, the photospheric radius is defined as the radius where the effective optical depth measured by an observer is unity:
    \begin{equation}
        \tau_{\rm CSM}=\int_{R_{\rm ph}}^{\infty}\kappa_{\rm eff}\rho_{\rm CSM}dr=1.
    \end{equation}
    As the system expands, the unshocked CSM becomes transparent, and the photosphere recedes into the shocked shell.
    During this phase, the photosphere is assumed to be co-located with the shocked shell ($R_{\rm ph}=r_{\rm sh}$), provided that the sum of the effective optical depths of the unshocked CSM and the shocked shell
    \begin{align}
        \tau_{\rm sh}
        &= \kappa_{\rm eff}\rho_{\rm sh}f_{\rm sh}r_{\rm sh}
         = \frac{\kappa_{\rm eff}M_{\rm sh}}{4\pi r_{\rm sh}^{2}}
         \notag\\
        &\simeq 1.6
        \left(\frac{\kappa_{\rm eff}}{10^{-3}\,\mathrm{cm^{2}\,g^{-1}}}\right)
        \left(\frac{M_{\rm sh}}{0.1\,M_\odot}\right)
        \left(\frac{r_{\rm sh}}{10^{14}\,\mathrm{cm}}\right)^{-2},
    \end{align}
    exceeds unity.
    \par
    Assuming a blackbody spectrum at the photosphere, the specific intensity is given by:
    \begin{equation}
        B_{\nu}=\frac{2h\nu^3}{c^2 \left(e^{\frac{h\nu}{k_{\rm B}T_{\rm ph}}}-1\right)},
    \end{equation}
    where $\nu$ is the frequency and $T_{\rm ph}$ is the photosphere temperature, given by:
    \begin{equation}\label{eq:Tph}
        T_{\rm ph}=\left(\frac{L}{4\pi \sigma_{\rm SB} R_{\rm ph}^2 }\right)^{\frac{1}{4}}.
    \end{equation}

    \begin{figure}[t]
        \centering
        \includegraphics[keepaspectratio, scale=0.72]{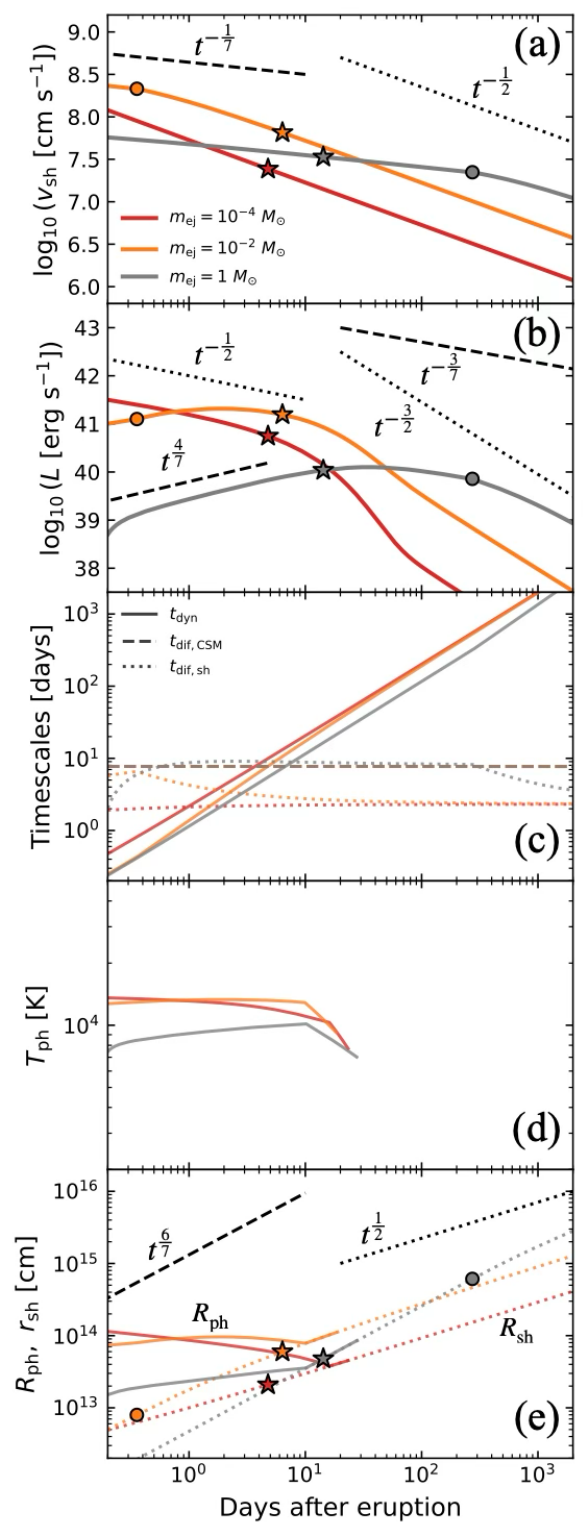}
            \caption{Temporal evolution of the shock velocity, bolometric luminosity, characteristic timescales, photospheric temperature, shock radius, and photospheric radius. For the characteristic timescales, $t_{\rm dif,csm}$ and $t_{\rm dif,sh}$ correspond to the first and the second terms of eq. \ref{eq:diffusion_time}, respectively.
            The circular symbols indicate the epoch when $t=\frac{r_{\rm sh}}{v_{\rm min}}$ (i.e., when the entire ejecta mass is swept up), and the star symbols mark the epoch when $t_{\rm dif}=t_{\rm dyn}$. 
            \label{fig:model_general}}
    \end{figure}
    
\section{General properties of models}\label{sec:general}
    This section shows the temporal evolution of the models described in Section \ref{sec:external_shock_model} and discusses their behaviors (see also Appendix \ref{app:solution} for details).
    Fig. \ref{fig:model_general} displays the results for models with ejecta mass of $m_{\rm ej}=10^{-4},~10^{-2},~\text{and}~1~M_{\odot}$, assuming $D=10^{17}~\rm g~cm^{-1}$ and $E_{\rm ej}=10^{48}~\rm erg$.
    \par
    Fig. \ref{fig:model_general}(a) shows the velocities of the shocked shell. Models with smaller ejecta masses exhibit higher initial shock velocities and faster decline rates. The time dependencies follow $v_{\rm sh}\propto t^{-\frac{1}{7}}$ for the $m_{\rm ej}=1~M_{\odot}$ model and $v_{\rm sh}\propto t^{-\frac{1}{2}}$ for the $m_{\rm ej}=10^{-4}~\text{and}~~10^{-2}~M_{\odot}$ models. This difference arises because the EOM changes once all the ejecta mass has been swept up by the shocked shell.
    In models with more massive ejecta, the deceleration of the shocked shell is more gradual because the ram-pressure from the unshocked ejecta continues to drive the shell over a longer timescale.
    \par
    Fig. \ref{fig:model_general}(b) shows the bolometric LCs. Models with higher initial ejecta velocities exhibit higher peak bolometric luminosities. Furthermore, several common temporal dependencies emerge in their LCs. The heating rate evolves as $H(t)\propto t^{-\frac{3}{7}}$ while the shell is continuously being shocked ($\dot{M}_{\rm ej,sh}>0$), and switches to $t^{-\frac{3}{2}}$ once the ejecta are fully swept up $(\dot{M}_{\rm ej,sh}=0)$. The fraction of the energy lost to radiation is proportional to $(1+\frac{t_{\rm dif}}{t_{\rm dyn}})^{-1}$. As illustrated in Fig. \ref{fig:model_general}(c), $t_{\rm dyn}\ll t_{\rm dif}$ and $t_{\rm dif}\simeq \rm constant$ during the early phase. Hence, the luminosity roughly scales as $L\propto H(t)t\propto t^{\frac{4}{7}}(\dot{M}_{\rm ej,sh}>0)~\text{or}~t^{-\frac{1}{2}}(\dot{M}_{\rm ej,sh}=0)$. Indeed, these early-phase temporal dependencies are visible in the modeled LCs. In the late phase, where $t_{\rm dyn}\gg t_{\rm dif}$ (Fig. \ref{fig:model_general}(c)), the deposited heating energy is immediately radiated away, resulting $L\simeq H(t)\propto t^{-\frac{3}{7}}(\text{for}~\dot{M}_{\rm ej,sh}>0)~\text{or}~t^{-\frac{3}{2}}(\text{for}~\dot{M}_{\rm ej,sh}=0)$.
    \par
    Fig. \ref{fig:model_general}(d) shows photospheric temperature. Since the opacity drops sharply when the temperature (eq. \ref{eq:temperature}) falls below $\sim10^4~\rm K$, the resulting photospheric temperature (eq. \ref{eq:Tph}) remains steady at $\sim10^4~\rm K$. Fig. \ref{fig:model_general}(e) demonstrates that the photosphere recedes into the shocked shell at $\sim10~\rm days$ for all models. Subsequently, the shocked shell itself acts as the photosphere, and the photospheric radius expands alongside the shell. Eventually, due to  the decreasing density and temperature of the shocked shell, the photosphere disappears; i.e., the shell becomes optically thin. As described above, these shock-powered transients are expected to be bright in the optical bands.

    \begin{figure*}[t]
    \centering
    \includegraphics[keepaspectratio, scale=0.8]{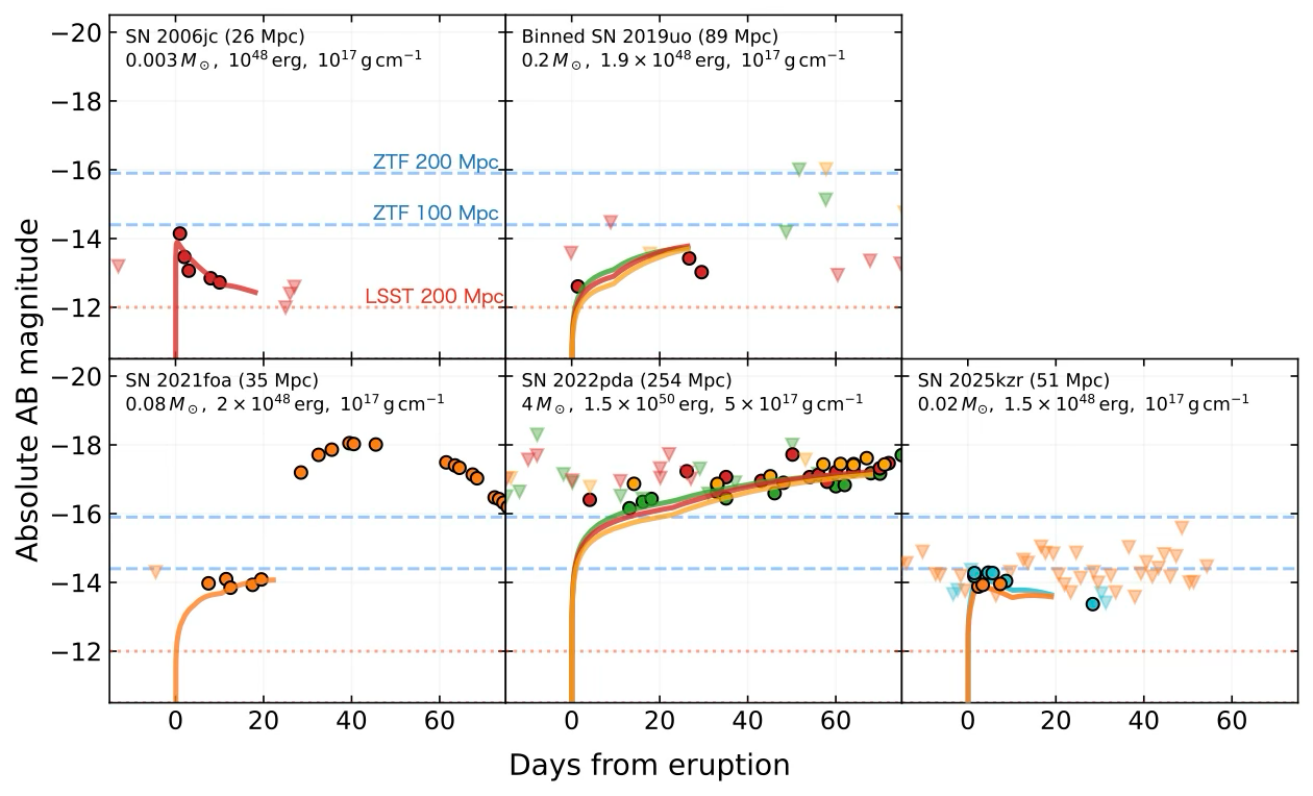}
        \caption{Synthetic multi-band LCs (solid lines) compared with observed precursors (data points).
        For SN 2006jc, the red line and symbols correspond to the $R$-band.
        For SNe 2019uo and 2022pda, the red, green and orange lines denote $r$, $g$ and $i$-bands of ZTF, respectively.
        For SN 2021foa and 2025kzr, the orange and cyan lines and symbols correspond to the ATLAS $o$ and $c$-band, respectively.
        The observatinal data for the precursors of SNe 2006jc, 2019uo, 2021foa, 2022pda and 2025kzr are taken from \citet{2007Natur.447..829P}, \citet{2021ApJ...907...99S}, \citet{2024ApJ...977..152F}, archival data of ZTF (see Appendix \ref{app:sec:sn2022pda}), and \citet{2026A&A...714A..86D}.
        The horizontal lines represent the single visit detection limits of ZTF (dashed) and LSST (dotted), for the same SNe but moved to the reference distances of 100 and 200 Mpc. The corresponding model parameters $(m_{\rm ej},~E_{\rm ej},~D)$ are described on top of each panel.  
        \label{fig:comparison}}
    \end{figure*}

\section{Application to the observed precursors}\label{sec:application}
    In this section, we compare our analytical models with the observed precursors and constrain the physical parameters $(m_{\rm ej},~E_{\rm ej},~D)$ required to reproduce their light curves (see Appendix \ref{app:sec:fit_param} for discussion on parameter degeneracies).
    Fig. \ref{fig:comparison} displays the observed precursors alongside our synthetic multi-band LCs.
    
    \subsection{SN 2006jc}\label{subsec:sn2006jc}
    The precursor detected two years prior to SN 2006jc exhibited the shortest duration of $\sim10~\rm days$ among observed SN Ibn precursors, rapidly fading from an absolute magnitude of -14 to -12 \citep[][]{2007Natur.447..829P}. This LC can be well reproduced using the parameter combination of $m_{\rm ej}=0.003~M_{\odot}$, $E_{\rm ej}=10^{48}~\rm erg$, and $D= 10^{17}~\rm g~cm^{-1}$. Two years after the precursor eruption, the shocked shell must have reached a radius of $r\sim10^{15}~\rm cm$ (e.g., see models shown in Fig. \ref{fig:model_general}), at which point the CC occured. Assuming no additional CSM was formed during the two years, the collision between the SN ejecta (expanding at $\sim 10^9~\rm cm~s^{-1}$) and this pre-existing CSM was expected to begin within $\simeq 10\rm~ days$ post-CC under the present scenario. For SN 2006jc, the rise time from CC to peak lumionsity is indeed constrained to $\lsim10\text{--}20~\rm days$ \citep[][]{2008MNRAS.389..113P}; hence, this precursor scenario is fully consistent with the observations of SN 2006jc itself.

    \subsection{SN 2019uo}\label{subsec:sn2019uo}
    The precursor to SN 2019uo was discovered by stacking the photometric data from ZTF into the temporal bins with the interval of 7 days each \citep{2021ApJ...907...99S}; the precursor reached an absolute magnitude of $-12\sim-13$ with a duration of $\simeq 30~\rm days$. Following \citet[][]{2020ApJ...889..170G} for the dust extinction correction, we find that the extinction-corrected LC can be reproduced using the parameter combination of $m_{\rm ej}=0.2~M_{\odot}$, $E_{\rm ej}=1.9\times10^{48}~\rm erg$, and $D= 10^{17}~\rm g~cm^{-1}$. This precursor occurred one year prior to the SN. Over that year, the shocked shell must have expanded to $10^{14}\text{--}10^{15}~\rm cm$, similar to the case of SN 2006jc. This is consistent with the rise time of $\lsim10~\rm days$ \citep[][]{2020ApJ...889..170G} from the CC to the peak lumionsity of SN 2019uo.

    \subsection{SN 2021foa}\label{subsec:sn2021foa}
    \citet{2022A&A...662L..10R} first reported an SN-precursor immediately preceding the rapid brightening of SN 2021foa in the ATLAS $o~\text{and}~c$-bands. The re-analysis by \citet{2024ApJ...977..152F} showed that the $c$-band detection may not be signification, and thus we adopt the $o$-band LC for our analysis using the dust extinction parameters reported by \citet{2024ApJ...977..152F}. This precursor reached an absolute magnitude of $-14$ and lasted for $\sim20~\rm days$ \citep[][]{2022A&A...662L..10R,2024ApJ...977..152F}. We find that the parameter combination of $m_{\rm ej}=0.08~M_{\odot}$, $E_{\rm ej}=2\times10^{48}~\rm erg$, and $D= 10^{17}~\rm g~cm^{-1}$ reproduces the LC of the precursor. Following the precursor phase, the eruption matter and the pre-existing CSM are impacted by the SN ejecta, driving primary emission of SN 2021foa.\par
    SN 2021foa was indeed classified as a ``transitional SN Ibn" \citep[][]{2024ApJ...977..152F}, indicating its progenitor and the surrounding CSM are H-poor but not H-free \citep[][]{2022A&A...662L..10R,2024ApJ...977..152F,2025MNRAS.537.2898G}. This may introduce an additional uncertainty in the model and the resulting physical parameters may change, since we use the He-dominated opacity that may underestimate the electron scattering opacity for the temperature of a few 10,000 K. However, we note that the effect is expected to be minor, since the oppacity difference is at most a factor of two even if hydrogen would dominate the opacity.

    \subsection{SN 2022pda}\label{subsec:sn2022pda}
    Compared to other SN Ibn precursors, the precursor of SN 2022pda was much brighter ($-16\text{--}-18\rm ~abs.~mag$) and longer lasting \citep[$\simeq70~\rm days$;][]{2022TNSAN.198....1F,2026ApJ..1004L..37C}. Such a luminous and long-lasting precursor requires much more energetic ejecta and dense CSM ($m_{\rm ej}=4~M_{\odot}$, $E_{\rm ej}=1.5\times 10^{50}~\rm erg$, and $D=5\times10^{17}~\rm g~cm^{-1}$). The eruption ejecta properties are much more extreme than found for SNe 2006jc, 2019uo, 2021foa and 2025kzr, and nearly reach to those typically found for `SN' ejecta, indicating diverse properties and possibly multiple channels to produce precursors of SNe Ibn.
    The high CSM density and the massive eruption ejecta found by the precursor model are further justified by the LC of SN 2022pda itself, which was substantially brighter than those of SNe 2006jc, 2019uo, 2021foa and 2025kzr (see Appendix \ref{app:sec:sn2022pda} and \citet{2026ApJ..1004L..37C}).
    \par
    As a caveat, we note that our synthetic LC appears slightly bluer than the observed data. It may be related to the host galaxy extinction correction, which is highly uncetain. For the precursor of SN 2022pda, we adopt the extinction correction estimated by \citet{2026ApJ..1004L..37C}, who measured the host-galaxy Na I D absorption in a spectrum of SN 2022pda. Nevertheless, the Na I D method has not been well calibrated for CCSNe \citep{2026ApJ..1008..128S}. 
    Furthermore, it is possible that the extinction properties might have changed in the precursor phase and the SN phase -- 
    dust grains might have formed in the shocked shell of the precursor. Note that the same caveat on the opacity as for SN 2021foa (Section \ref{subsec:sn2021foa}) applies to SN 2022pda, a transitional SN Ibn/IIn \citep[][]{2026ApJ..1004L..37C}.

    \subsection{SN 2025kzr}\label{subsec:sn2025kzr}

    The precursor of SN 2025kzr emerged $\simeq55~\rm days$ prior to the SN and remained detectable for at least $\sim30~\rm days$, reaching an absolute magnitude of $\sim-14$ in the ATLAS $c$-band \citep[][]{2026A&A...714A..86D}. Following \citet{2026A&A...714A..86D} for the distance and dust extinction corrections, we find that the extinction-corrected LCs can be reproduced using the parameter combination of $m_{\rm ej}=0.02~M_{\odot}$, $E_{\rm ej}=1.5\times10^{48}~\rm erg$, and $D=10^{17}~\rm g~cm^{-1}$. The inferred eruption properties are comparable to those obtained for the precursors of SNe 2006jc, 2019uo and 2021foa. These ejecta and CSM properties are further supported by the observations of SN 2025kzr itself (see Appendix \ref{app:subsec:csmmass} and \citet{2026A&A...714A..86D}). By the time of CC, the shocked shell must have expanded to a few $\times10^{14}~\rm cm$, which is consistent with the rise time of $\simeq6~\rm days$ from CC to the peak luminosity of SN 2025kzr.

    \subsection{Limitation and Future perspective}\label{subsec:sn2023fyq}
    In the above examples, the CSM densities derived from the precursor modeling are found to be largely consistent with the typical value infered from the SN Ibn LCs \citep[e.g.,][]{2022ApJ...927...25M}. This adds a support to the shock-interaction scenario for the precursor as suggested in the present work. However, an exception is found for SN 2023fyq; its precuros exhibited an exceptionally long duration of a few 100 days \citep[][]{2024A&A...684L..18B,2024ApJ...977..254D}. Such a long-duration precuros can not be reproduced within the shock-powered scenario regardless of the choice of the ejecta parameters $m_{\rm ej}$ and $E_{\rm ej}$ (see Appendix \ref{app:sec:fit_param}), if we adopt $D \sim 10^{17}~\rm g~cm^{-1}$ which is motivated by the LC of SN 2023fyq similar to typical SNe Ibn. Therefore, this precursor likely had a different physical origin, such as an accretion disk-powered transient \citep[][]{2024OJAp....7E..82T}. The case of SN 2023fyq highlights the diversity of powering mechanisms for pre-supernova outbursts and their progenitor stars.
    \par
    The detection limits for the ZTF survey \citep[][]{2019PASP..131a8002B} and the Legacy Survey of Space and Time (LSST) survey of the Rubin observatory \citep[][]{2019ApJ...873..111I} are also plotted in Fig. \ref{fig:comparison}. The LSST will be capable of detecting faint precursors ($-12\text{--}-14$ abs. mag) out to distances beyond 200 Mpc, even in a single-visit observation. This will dramatically increase the number of observed precursors, allowing to study their underlying population(s) to be robustly elucidated.

    \begin{figure}[t]
        \centering
        \includegraphics[keepaspectratio, scale=0.55]{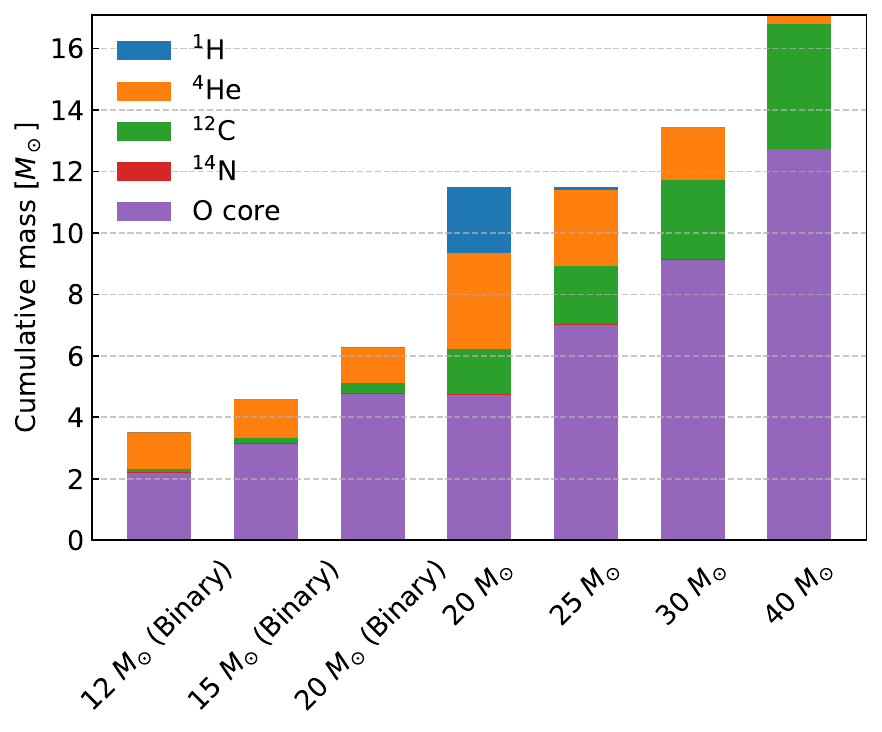}
            \caption{Cumulative masses of the primary elements in the progenitor models generated by \texttt{MESA}. 
            \label{fig:mesa_models}}
    \end{figure}

    \begin{table*}[htbp]
    \caption{
    Summary of the parameters for the CHIPS simulations. $M_{\rm *}$ and $M_{\rm env}$ are masses of stellar and its envelope.
    \label{table:param_chips}}
    \begin{tabular}{cccccccc} \hline
       Model 
       & $M_{\rm *}$ [$M_{\odot}$]
       & injection layer
       & $M_{\rm env}$ [$M_{\odot}$]
       & $f_{\rm inj}\equiv |E_{\rm inj}/E_{\rm env}|$ [-]
       & $t_{\rm dyn}$ [s]
       & $\Delta t_{\rm inj}$ [s]
       \\ 
       \hline
            $12~M_{\odot}$ (Binary)& 3.5 & He & 0.5  & 0.3,~0.5,~1.0  &$5.8\times10^4$ & 1000 \\
            $15~M_{\odot}$ (Binary)& 4.6 & He & 1.3 & 0.1,~0.25,~0.5,~0.9    & $1.2\times10^4$& 10 \\
            $20~M_{\odot}$ (Binary)& 6.3 & He & 1.5 & 0.3,~0.5,~0.9    & $3.6\times10^3$& 10 \\
            $20~M_{\odot}$& 11.5& H& 3.2 & 0.3,~0.8  &$4.1\times10^7$ & 1000      \\
            $25~M_{\odot}$& 11.5& He& 2.5  & 0.2,~0.3,~0.5,~0.9 & $9.3\times10^2$& 10     \\ 
            $30~M_{\odot}$  & 13.4 &  He& 1.5 & 0.1,~0.3,~0.8,~1.0,~3.0  & $7.1\times10^2$& 10       \\
            $40~M_{\odot}$& 17.1& C & 0.97 & 0.1,~0.3,~0.8,~1.0,~3.0 & $6.3\times10^2$& 10  \\
       \hline
    \end{tabular}
    \end{table*}

    \begin{figure}[t]
        \centering
        \includegraphics[keepaspectratio, scale=0.6]{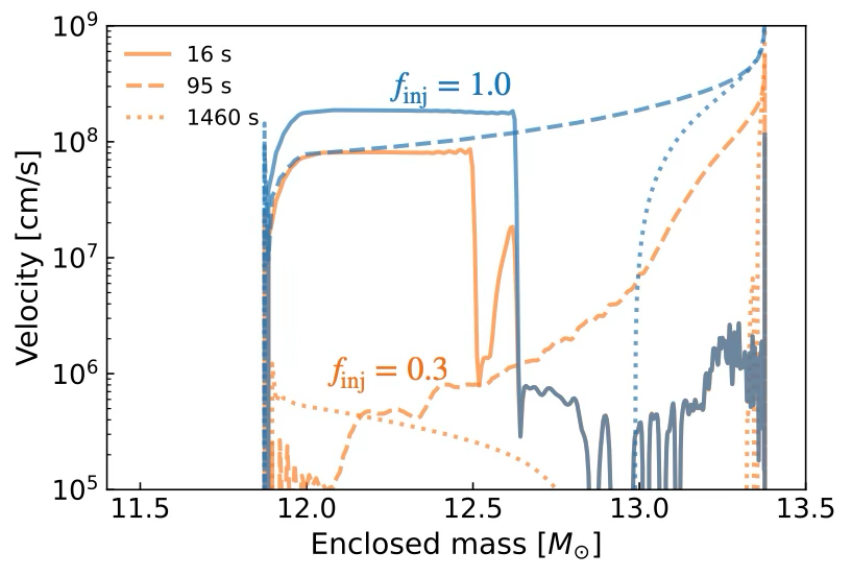}
            \caption{
            Hydrodynamical evolution simulated by \texttt{CHIPS} for a stripped-envelope star model with $M_{\rm ZAMS}=30~M_{\odot}$. The times indicated in the legend refer to the elapsed time since the onset of the energy injection. 
            Once sufficetnly longer time than the dynamical timescale has elapsed, most of the material remains gravitationally bound in the case of $f_{\rm inj}=0.3$, whereas a good fraction of the envelope becomes unbound in the case of $f_{\rm inj}=1.0$. 
            \label{fig:chips_velocity}}
    \end{figure}

    \begin{figure*}[t]
        \centering
        \includegraphics[keepaspectratio, scale=1.0]{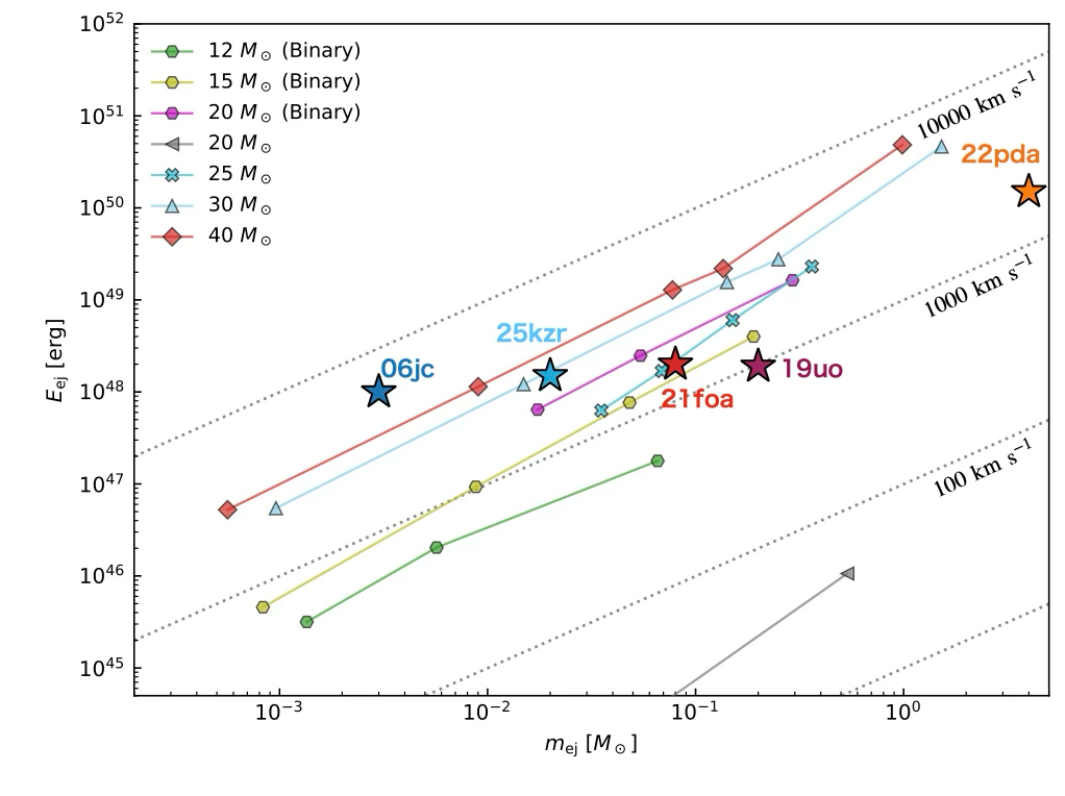}
            \caption{
            The parameter space for the unbound ejecta properties obtained from the \texttt{CHIPS} simulations. The dashed lines represent the average ejecta velocities. 
            The star symbols indicate the ejecta parameters inferred for the observed SN Ibn precursors.
            \label{fig:chips_map}}
    \end{figure*}
\section{Hydrodynamical simulations of Massive star eruption}\label{sec:chips}
    \subsection{Methods of MESA and CHIPS simulations}\label{subsec:mesa_chips_simulations}
    We investigate if and how the properties of the eruption ejecta could be connected to the nature of the progenitor stars, by using the Modules for Experiments in Stellar Astrophysics (\texttt{MESA}) code, version 24.03.01\footnote{https://zenodo.org/records/10783349} \citep[][]{Paxton2011,Paxton2013,Paxton2015,Paxton2018,Paxton2019,Jermyn2023}, and Complete History of Interaction-powered Supernovae (\texttt{CHIPS}) code, version 2 \footnote{10.5281/zenodo.10067651 \citep[][]{CHIPS}} \citep[][]{2020PASJ...72...67T,2020A&A...635A.127K,2022ApJ...929..177T,2024ApJ...961...67T,2021PASJ...73.1128T}. 
    The \texttt{CHIPS} code can simulate eruptions of stellar envelopes using stellar models created by \texttt{MESA}, by artificially injecting energy into their envelopes. The exact physical origin of this injected energy is beyond the scope of this study and this is postponed to the future. We emphasize, however, that SN precursors themselves serve as crucial tracers for understanding the properties of giant eruptions and their progenitor stars \citep[e.g.,][]{2010MNRAS.405.2113D,2020A&A...635A.127K,2021MNRAS.501.4266L,2022ApJ...936..114M,2026ApJ...998..128Z}.
    \par
    First, we construct massive star models with zero-age main-sequence (ZAMS) masses of $M_{\rm ZAMS}=20,~25,~30~\text{and}~40~M_{\odot}$, using model paramaters following test suite \texttt{zams\_to\_cc\_80}. These models are eolved to the point when the carbon-burning finishes in the core, which are then used as inputs for the subsequent CHIPS simulations.
    The MESA inlists used to construct these four single-star models have been deposited on Zenodo (reserved DOI: \texttt{10.5281/zenodo.24162119}).
    In addition to these (single) massive star models, we also utilize the lower core-mass H-poor star models with $M_{\rm ZAMS}=12,~15~\text{and}~20~M_{\odot}$ provided by \citet{2021A&A...656A..58L}. For these models, the hydrogen-rich envelope was removed by Case B mass transfer.
    Fig. \ref{fig:mesa_models} illustrates the primary elemental masses of the \texttt{MESA} models.
    Almost all models are hydrogen-poor due to either strong stellar winds or the forced removal of the hydrogen envelope, except for the $20~M_{\odot}$ model. Note that our parameter space of the stellar mass is much broader than that of \citet{2020A&A...635A.127K}, who adopted Wolf-Rayet (W-R) stars of $M_{\rm ZAMS}=50~M_{\odot}$.
    \par
    In the \texttt{CHIPS} simulations for the eruption, energy is injected into the bottom of the stellar envelopes using parameters summarized in Table \ref{table:param_chips}. 
    The total injection energy ($E_{\rm inj}$) is controlled by $f_{\rm inj}$, the ratio of the injected energy to the binding energy of the envelope ($E_{\rm bind}$).
    The parameter $\Delta t_{\rm inj}$ is the duration of the energy injection. As long as $\Delta t_{\rm inj}$ is much shorter than the dynamical timescale of the envelope, the resulting mass loss is insensitive to it \citep[][]{2022ApJ...930..168K,2024ApJ...961...67T}. Hence, in order to simplify the prameter space, we set $\Delta t_{\rm inj}$ to be sufficiently small, following \citet{2024ApJ...961...67T}.

\subsection{Comparison to the observed precursors}\label{subsec:chips_comparison}
Fig. \ref{fig:chips_velocity} displays the hydrodynamical evolution of the $M_{\rm ZAMS}=30~M_{\odot}$ model. 
In the case of $f_{\rm inj}=1.0$, the shock wave first propagates through the helium envelope, and reaches the stellar surface at 95 s after the onset of the energy injection. After approximtely two times larger than dynamical timescale ($t_{\rm dyn}$) of the envelope has elapsed (1460 s), the matterial exterior to $\gsim 13~M_{\odot}$ ($\sim 0.4 M_\odot$) becomes unbound.
In the case of $f_{\rm inj}=0.3$, the shock propagation proceeds similarly, but almost all the envelope remains gravitationally bound at 1460 s with only a small amount of the materials is ejected ($\sim 2 \times 10^{-2} M_\odot$).\par 

In this study, we focus on the unbound material, tracking its kinetic energy ($E_{\rm ej}$) and mass ($m_{\rm ej}$) to draw comparisons with the ejecta properties inferred from the SN Ibn precursors discussed in Section \ref{sec:application}. 
The unbound region is defined based on the velocity structure at a time significantly longer than the dynamical timescale of the envelope; tracking the velocity inward from the outermost cell, the unbound region is defined as the region interior to the first cell where a negative velocity appears. 
Notably, for $f_{\rm inj}= 3.0$ models, all cells exhibit positive velocities, meaning that the entire envelope becomes unbound.\par

The properties of the unbound ejecta simulated by \texttt{CHIPS} are shown in Figure \ref{fig:chips_map}.
We find that the average ejecta velocity, defined as $(2E_{\rm ej}/m_{\rm ej})^{0.5}$, is roughly determined by the surface escape velocity, and is largely independent of $f_{\rm inj}$. Thus, more compact stars show higher average velocities \citep[see also][]{2020A&A...635A.127K}.
This finding strongly suggests that the progenitors of SNe 2006jc, 2019uo, 2021foa, 2022pda and 2025kzr are (single) massive W-R stars of $M_{\rm ZAMS}\gtrsim 25~M_{\odot}$ or He stars of $M_{\rm ZAMS}\simeq 15\text{--}20~M_{\odot}$ in binary systems.
To be more precise, the average velocity slightly increases as $f_{\rm inj}$ increases, since inner with higher escape velocities are expelled \citep[][]{2020A&A...635A.127K}. Especially, once the entire envelope is ejected for the higher value of $f_{\rm inj}$, then the velocity is set by the injected energy (for fixed $m_{\rm ej}$ set by the progenitor model).\par
This caveat would not affect the conclusions regarding for SNe 2006jc, 2019uo, 2021foa and 2025kzr, since their precursor properties are covered by the models with $f_{\rm inj} < 1$, for a large grid of the progenitor models. A possible exception is SN 2022pda -- a highly energetic eruption ($f_{\rm inj}\gg 1$) from a $12~M_{\odot}$ (Binary) model may not be redily rejected. 
Nevertheless, such an event is highly improbable because the final stellar mass ($3.5~M_{\odot}$; Fig. \ref{fig:mesa_models}) is too small to explain both of the erption mass ($\sim4~M_{\odot}$; Fig. \ref{fig:comparison}) and the subsequent SN ejecta mass \citep[$\sim 10~M_{\odot}$;][]{2026A&A...708A.270F,2026ApJ..1004L..37C}.\par

Both massive W-R stars and low-mass He stars have been proposed as the progenitors of SNe Ibn so far \citep[][]{2008MNRAS.389..113P,2022ApJ...930..119W,2022ApJ...927...25M}.
The present results, however, eruptions from the lowest-mass He-star progenitors ($M_{\rm ZAMS}\lesssim\rm 12~M_{\odot}$) struggle to reproduce the observed precursor brightness because of their low ejecta velocities.
Hence, we conclude that the progenitors of these precursors (and therefore of these SNe) are W-R stars with $M_{\rm ZAMS}\gtrsim 25~M_{\odot}$. We note that the ejecta velocity of $\gtrsim 1000~\mathrm{km~s^{-1}}$ required to reproduce the precursors should be regarded as a lower limit, since we neglect $v_{\rm CSM}$ in this study. Accounting for a nonzero CSM velocity may favor more massive progenitors, but would not alter our conclusion.

\section{Progenitor scenarios for SNe Ibn}\label{sec:progenitor}
In the previous sections, we showed that W-R stars are the most promising candidates for the progenitors of SN Ibn precursors.
However, directly linking the mechanisms driving these stellar outbursts to their final fate at CC remains challenging.
In this section, we discuss posssible mechnisms for the precursor eruption and observational implications for the SN Ibn progenitors.
\subsection{Progenitor and Eruption mechanisms}\label{subsec:massloss}
The wave driven mass-loss scenario, in which energy generated by late-stage nuclear burning is efficiently transmitted to the stellar surface, is a promising mechanism to explain pre-CC stellar eruptions \citep[e.g.,][]{2018MNRAS.476.1853F}. Numerical simulations by \citet{2021ApJ...923...41L} for stripped stars predict that the energy of a few $10^{47}\rm ~erg$ can be transmitted to the stellar surface. This energy budget is compatible to those required for the precursors of SNe 2006jc, 2019uo, 2021foa and 2025kzr, though it falls short for SN 2022pda precursor. A major challenge in this scenario is the timscale; \citet{2021ApJ...923...41L} showed that most energy is generated within the final week prior to CC. While this timing may be consistent with the precursors of SNe 2021foa and 2025kzr, it conflicts with those of SNe 2006jc and 2019uo, which erupted $\sim1~\rm yr$ prior to the SNe. Alternatively, for low-mass He-stars \citep[$M_{\rm ZAMS}=11~M_{\odot}$;][see also \citet{2019ApJ...878...49W,2020ApJ...890...51E}]{2022ApJ...930..119W}, energy of $\sim 10^{47}\rm ~erg$ can be transmitted to the stellar surface $\sim1~\mathrm{yr}$ prior to its CC. While the timing matches precursors of SNe 2006jc and 2019uo, the escapa velocity of these low-mass stars is insufficient to reproduce the observed precursors (Appendix \ref{app:sec:fit_param}).
\par
Another compelling mechanism is the pulsational pair-instability (PPI) triggered in very masssive stars \citep[e.g,][]{2007Natur.450..390W}. For instance, \citet{2016MNRAS.457..351Y} demonstrated that stripped envelpe stars of $50\text{--}60~M_{\odot}$ can experience PPI eruptions ejecting $\sim1~M_{\odot}$ with kinetic energies of $\sim 10^{50}~\rm erg~s^{-1}$ \citep[see also e.g.,][]{2007Natur.450..390W,2017ApJ...836..244W,2019ApJ...887...72L}. While this matches the energetic precursor of SN 2022pda, it is too extreme to explain the faint precursors of SNe 2006jc and 2019uo. 
\par
There are some observations (e.g., in optical and X-ray bands) that point to W-R stars as their progenitors. In CSM-interacting SNe, narrow absorption lines are believed to reflect the velocity of the unshocked CSM, which might thus provide the escape velocities of the progenitors. 
\citet{2017ApJ...836..158H} first conducted an analysis of optical spectra for a large samples of SNe Ibn, and showed that they typically show the absorption line velocities of $\sim 1000-2000~\rm km~ s^{-1}$ \citep[see also][]{2026A&A...708A.270F}. Recently, SN Ibn 2024abvb has been reported to show the narrow absorption lines of O with $\sim 2000$ km s$^{-1}$ \citep[][]{2026MNRAS.tmp..363A,2026ApJ..1002...62H,2026A&A...710A..35A,2026arXiv260216227S}. 
In addition, based on X-ray LC modeling that incorporates photoelectric absorption, \citet{2025ApJ...980...86I} found that the CSM of the prototypical SN Ibn 2006jc should have mass fractions of (He, C, O)=(0.4, 0.3, 0.3), being consistent with the C/O-rich chemical abundance characteristic of a W-R star. Hence, the properties of not only precursors but also SNe Ibn themselves indicate that W-R stars are promising progenitors. We emphasize the need to explore a broader parameter space within the above-mentioned scenarios (wave-driven outbursts or PPI) as well as to seek for alternative mechanisms \citep[e.g.,][]{2024ApJ...966...30T}.

\subsection{Implications for the Wolf-Rayet Progenitors}\label{subsec:ccsne}
The late-time LC tails of SNe Ibn suggest that their  synthesized $\rm ^{56}{Ni}$ mass is lower than $0.01\text{--}0.1~M_{\odot}$ \citep[e.g.,][]{2016ApJ...824..100M,2022ApJ...927...25M}. This limit is significantly lower than the canonical $\rm ^{56}Ni$ mass observed in SNe Ib/c \citep[e.g.,][for samples of SNe Ib/c]{2020A&A...641A.177M,2021ApJ...918...89A}, whose progenitors are expected to be stars of $M_{\rm ZAMS} \lsim 20~M_{\odot}$ in binary systems \citep[e.g.,][]{2019NatAs...3..434F}. \par
\citet{2022ApJ...927...25M} suggested that this likely hints that the progenitors of SNe Ibn are distinct from canonical SNe Ib/c, dominated either by the lower-mass stars ($M_{\rm ZAMS} \sim 8 - 10 M_\odot$) or higher-mass stars ($M_{\rm ZAMS} \gsim 20 M_\odot$). They further argued that the lower-mass scenario is unlikely, based on their LC models compared to a sample of SNe Ibn. Our independent constraints from the precursor eruption properties further support the high-mass interpretation. \par
It has not been clarified, both theoretically and observationally, how much $^{56}$Ni is produced by CC explosions of W-R stars. Indeed, it is even not clear if their CCs are accompanied by SN explosions (i.e., they may collapse to a black hole without an SN), and this issue has been under debate. In view of the Galactic chemical evolution, it has been argued that at least a fraction of W-R stars must explode as SNe \citep{suzuki2018ApJ...852..101S,2026ApJ..1007..125O}. Some possible observational counterparts of such SNe from massive W-R stars have been suggested \citep[e.g.,][]{iwamoto1998Natur.395..672I,taddia2016A&A...592A..89T,maeda2026PASJ...78L...1M}, which however may not represent the whole population, leaving SNe Ibn as one possible channel (see Section~\ref{subsec:connection} for furtehr discussion). \par
For an explosion of a W-R star, a scenario has been suggested in which an SN explosion is accompanied by fallback of inner material that fails to reach the escape valocity of the central remnant, i.e., neutron star \citep[e.g.,][]{1995ApJS..101..181W,2010ApJ...719.1445M,2023ApJ...957...68B}. The fallback may lead to black hole (BH) formation, and supress the ejection of $\rm ^{56}Ni$. The remaining unbound material then collides with the CSM to power a luminous SN Ibn even if the explosion itself is weak. Under this scenario, assuming the CC of a W-R star with $M_{\rm ZAMS}= 25~M_{\odot}$, a fallback mass of $\simeq1\text{--}10~M_{\odot}$ is preferred, given that the ejecta mass of SNe Ibn is inferred to be $\simeq\mathrm{a~few~\text{to}~10}~M_{\odot}$ from LC modeling \citep[e.g.,][]{2022ApJ...927...25M,2026A&A...708A.270F}. This process would leave behind a BH of $\simeq\mathrm{a~few~\text{to}~10}~M_{\odot}$. Hence, SNe Ibn might be BH-forming SNe, and give us implication for explodability of stripped envelope massive stars \citep[see e.g.,][and references therein]{2026A&A...707A.390L}. \par

\subsection{Possible Origins of Pre-existing CSM}\label{subsec:pre_csm}
In the present model, the precursor emission is powered by the collision between the eruption ejecta and the pre-existing CSM. However, we did not explicitly specify the origin of the pre-existing CSM assumed in eq. \ref{eq:csm}. Therefore, our modeling does not uniquely determine how this material was formed. This is an important caveat in interpreting the physical origin of the inferred CSM. A basic requirement is that the pre-existing CSM should move sufficiently more slowly than the later eruption ejecta, so that the latter can catch up and collide with it. 
\par 
In the single-star scenario, the CSM may have been produced by mass-loss episodes preceding the observed precursor; the observed precursor might be created by one of sucsessive multiple eruptions (i.e., the eruption modeled here may become part of the CSM observed for SNe Ibn). In this case, earlier eruption(s) might remain only marginally unbound or expand relatively slowly, which may then act as the pre-existing CSM for a subsequent faster eruption. For example, pulsational pair-instability (PPI) can naturally lead to multiple eruptions from very massive stars \citep[][]{2007Natur.450..390W}. On the other hand, it is not clarified whether (canonical) W-R stars can produce multiple eruptions with the required timing and velocity structure, e.g., through wave-driven outbursts \citep[][]{2018MNRAS.476.1853F}.
\par

Binary interaction provides another possible channel for producing the pre-existing CSM. In this scenario, mass lost through the L2 Lagrange point or related binary-driven outflows can create a relatively slow and dense CSM around the progenitor system. Such L2 overflows are expected to have characteristic velocities of order 0.3 times the escape velocity of the binary system \citep[e.g.,][]{2016MNRAS.455.4351P}. In this scenario, the pre-existing CSM and the eruption ejecta responsible for the observed precursor are not necessarily produced by the same physical mechanism. The reported candidate companion for the progenitor of SN 2006jc also suggests that binary interaction might have an important role in the SN Ibn progenitor systems \citep[][]{2016ApJ...833..128M,2020MNRAS.491.6000S}.
\par
Infrared observations of SNe Ibn provide further clues. Near-infrared emission associated with dust has been detected in SNe Ibn 2006jc, OGLE-2012-SN-006, and 2023xgo, implying dust masses of $\sim10^{-4}\text{--}10^{-2}~M_{\odot}$ around these events \citep[][]{2008MNRAS.389..141M,2021ApJ...914..125G,2025ApJ...990L..44Y}. Assuming the standard dust-to-gas mass ratio of 0.01 \citep[][]{1983ApJ...274..175D}, the corresponding gas masses are $\sim10^{-2}\text{--}1~M_{\odot}$, broadly comparable to the ejecta masses inferred for the observed SN Ibn precursors in this study (Fig. \ref{fig:chips_map}). This is compatible with the interpretation that the W-R progenitors of SNe Ibn experience multiple mass-loss episodes, shaping the CSM environment around SNe Ibn. However, dusty CSM can also be produced in the binary-interaction scenario, and therefore the infrared observations alone do not uniquely identify the origin of the pre-existing CSM. Distinguishing between these possibilities will require new observational and theoretical constraints.

\subsection{Implications for the diverse natures of the fate of W-R stars}\label{subsec:connection}
Present work suggests that SNe Ibn are explosion of massive W-R stars with $M_\mathrm{ZAMS} \gtrsim 25~M_\odot$. However, it remains theoretically unclear whether the CC of such massive W-R stars generally produces successful SN explosions. Numerical simulations have suggested that massive stars with compact cores are prone to failed neutrino-driven explosions, in which most or all of the stellar material collapses into a BH without producing an observable SN \citep[e.g.,][]{2003ApJ...591..288H, 2011ApJ...730...70O, 2016ApJ...818..124E, 2016ApJ...821...38S,2023ApJ...957...68B}.\par

Assuming the Salpeter initial mass function, the fraction of CC progenitors ($M_{\rm ZAMS} > 8~M_\odot$) with masses above the single-star W-R threshold at solar metallicity ($M_{\rm ZAMS} \simeq 25~M_\odot$) is $\sim 20\%$ \citep[e.g.,][]{2011MNRAS.412.1522S}. An independent estimate based on the observed W-R star population in the Local Group yields a consistent range of $\sim 3$--$20\%$ \citep{2022ApJ...927..180P}. In contrast, SNe~Ibn constitute only $\sim 1$--$2\%$ of CCSNe by volume-limited estimates \citep{2025A&A...698A.305M, 2025A&A...703A..34P}. This large discrepancy implies that only a small fraction of W-R stars result in SNe~Ibn following the CC. This indicates that some special condition must be satisfied for a W-R star to die as an SN~Ibn.\par

One such condition may be rapid rotation. In the collapsar model for gamma-ray bursts (GRBs) and associated SNe Ic-BL \citep{1993ApJ...405..273W, 1999ApJ...524..262M}, a rapidly rotating W-R star is hypothesized to collapse to a BH with an accretion disk, driving an SN explosion by jets and disk outflows even if the neutrino-driven mechanism fails \citep[e.g.,][]{2013ApJ...772...30D}. SNe~Ibn could represent low-energy \citep[$\sim10^{51}~\rm erg$ for SNe Ibn;][]{2022ApJ...927...25M} counterparts of the jet-driven explosions of rapidly rotating stars, which might represent the regime of a `weak' explosion powered primarily by the neutrino-heating mechanism \citep[e.g.,][]{2022MNRAS.510.5535J,2022MNRAS.512.2489O}.
Such rapid rotation lies near the high end of predictions from stellar-evolution and core-collapse calculations \citep[e.g.,][]{2000ApJ...528..368H,2005ApJ...626..350H,2006ApJS..164..130O,2007A&A...465L..29C} and is therefore unlikely to be typical of massive-star progenitors; this would naturally account for the rarity of SNe~Ibn as well as SNe~Ic-BL.
\par
An interesting link may then emerge between SNe Ibn and SNe Ic-BL (and GRB-SNe). 
A fraction of SNe Ic-BL also show evidence for precursor activity and dense CSM; SN 2018gep exhibited precursor emission reaching -14 abs. mag and early shock breakout within a CSM shell of $\sim0.02~M_{\odot}$ \citep{2019ApJ...887..169H}, and SN 2026gzf/EP260321a showed pre-explosion variability over $\sim12$ yr and an early blue excess produced by the interaction with CSM of $\sim0.02~M_{\odot}$ \citep{2026arXiv260610009C, 2026ApJ..1006L..13O, 2026arXiv260610002M,2026ApJ..1008L...3W}. These cases demonstrate that the W-R progenitors of engine-driven explosions, including GRB-SNe and SNe Ic-BL, can also exhibit precursor activity and dense CSM reminiscent of SNe Ibn. Further study will be required to clarify whether the two classes share a common progenitor channel or arise from distinct evolutionary paths.

\section{Summary}\label{sec:summary}

In the present study, we have developed a model for the shock-powered transient scenario, in which precursor emission is powered by the collision between eruption ejecta and pre-existing CSM. We have compared our synthetic multi-color LCs with the observed SN~Ibn precursors and constrained the eruption properties. Our findings are summarized as follows:
 
\begin{enumerate}
\item The shock-powered transient model predicts that the bolometric luminosity initially rises as the eruption ejecta collide with the CSM, peaks when the energy input and radiative diffusion balance, and then declines as the heating rate drops. The peak luminosity is higher for higher ejecta velocities. The photospheric temperature remains at $\sim 10^4~\rm K$ due to the opacity drop at lower temperatures, indicating that these transients are bright in the optical bands.
 
\item The precursor LCs of SNe~2006jc, 2019uo, 2021foa, 2022pda, and 2025kzr are well reproduced by our models with $D = 10^{17}$--$5\times10^{17}$~g~cm$^{-1}$, $m_\mathrm{ej} = 0.003$--$4~M_\odot$, and $E_\mathrm{ej} = 10^{48}$--$1.5 \times 10^{50}$~erg. The inferred CSM parameters are largely consistent with those derived from the SN LC modeling, supporting the shock-interaction scenario. Also, the inffered eruption properties may be sufficient to form the CSM around SNe Ibn by sucsessive multiple eruptions. 

\item The inferred eruption properties and timing show diversity: the most massive and energetic eruption (2022pda) nearly reaches the properties of `SN' ejecta, and the delay from the precursor to CC ranges from $\lesssim$ a few months (2021foa, 2022pda, 2025kzr) to $1\text{--}2~\rm yr$ (2006jc, 2019uo). While the precursors of SNe 2021foa, 2022pda and 2025kzr may be realized by activities of W-R stars in their final phase, no existing model of W-R stars accounts for both the energetics and the timing of all precursors; one possible exception is a PPI eruption mechnism that may explain the properties of the energetic and massive precuror ejecta of SN 2022pda. 
It indicates that multiple origins may underlie the SN Ibn precursors. The possible multiple origins are further highlighted by SN~2023fyq, whose faint and long-duration precursor cannot be explained within this framework. 

\end{enumerate}

We have further conducted \texttt{MESA} and \texttt{CHIPS} simulations to explore the properties of mass eruptions from hydrogen-poor stars. Based on the results, we have discussed the implications for the CC explosion mechanism and the connection to SNe~Ic-BL. The findings are summarized as follows:
 
\begin{enumerate}
\item The average ejecta velocity of the eruption is roughly determined by the surface escape velocity and is largely independent of the injected energy fraction $f_\mathrm{inj}$. Comparison with the precursor-inferred ejecta properties indicates that the lowest-mass He-star models struggle to reproduce the observed precursor brightness because of their low ejecta velocities. Some binary He-star models remain viable based on the eruption properties alone, but further consideration of the $^{56}$Ni masses favors massive W-R progenitors with $M_\mathrm{ZAMS}\gtrsim25~M_\odot$.

\item The low $^{56}$Ni mass inferred for SNe~Ibn ($< 0.01$--$0.1~M_\odot$), combined with the massive W-R progenitors suggested by the present work, favors a scenario in which the CC is accompanied by substantial fallback onto the central remnant, leading to BH formation.
 
\item The predicted W-R death rate ($\sim 3$--$20$\% of CCSNe) significantly exceeds the observed SN~Ibn rate ($\sim 1$--$2$\%), implying that additional conditions are required for a W-R star to produce an SN~Ibn. Rapid rotation is a possible candidate. Rapidly rotating progenitors may produce jet-driven explosions in the collapsar framework, or `weak' explosions powered primarily by neutrino heating.

\item This picture is supported by the detection of precursor activity and dense CSM around some SNe~Ic-BL (e.g., SNe~2018gep and 2026gzf), suggesting a link between SNe~Ibn and W-R explosions.
\end{enumerate}

\section{Notation of Physical Constants in this paper}\label{sec:phyconst}
$h$: Planck constant\par
$c$: speed of light\par
$k_{\rm B}$: Boltzmann constant\par
$\sigma_{\rm SB}$: Stefan-Boltzmann constant\par

\appendix

\section{Analytical Solutions of Eruption Ejecta-CSM interaction model}\label{app:solution}

In this section, we present the time-dependent evolution model for the eruption ejecta-CSM interaction, largely following \citet{1982ApJ...259..302C} and \citet{2003LNP...598..171C}. We assume that the eruption ejecta homologously expand and the ejecta density profile is expressed as $\rho_{\rm ej}(v_{\rm ej},t)=At^{-3}v_{\rm ej}^{-9}~~~(v_{\rm ej}\ge v_{\rm min})$, where
\begin{equation}
    A=\frac{[2(n-5)E_{\rm ej}]^{\frac{n-3}{2}}}{4\pi[(n-3)m_{\rm ej}]^{\frac{n-5}{2}}},
\end{equation}
\begin{equation}
    v_{\rm min}=\left[\frac{2(n-5)E_{\rm ej}}{(n-3)m_{\rm ej}}\right]^{\frac{1}{2}}.
\end{equation}
Note that the following discussion need modification for the ejecta density slope of $n=3,~4$ and $5$ due to mathematical divergences.
When $M_{\rm ej,sh}<m_{\rm ej}$ (hereafter `phase A'), eq. \ref{eq:eom} can be rewritten as:
\begin{equation}
\begin{split}
    &\left[ 4\pi D r_{\rm sh,A}+\frac{4\pi A t^{n-3}}{(n-3)r_{\rm sh,A}^{n-3}}\right]\frac{dv_{\rm sh,A}}{dt}=\\
    &4\pi r_{\rm sh,A}^{2}\left[
    \frac{A t^{n-3}}{r_{\rm sh,A}^{n}}\left(\frac{r_{\rm sh,A}}{t}-v_{\rm sh,A}\right)^2-\frac{Dv_{\rm sh,A}^2}{r_{\rm sh,A}^{2}}
    \right],
\end{split}
\end{equation}
As time progresses, $M_{\rm ej,sh}$ reaches $m_{\rm ej}$ at the transtion time $t_{\rm trans}$, which is given by:
\begin{equation}
    t_{\rm trans}=\frac{(n-3)^{\frac{1}{2}}m_{\rm ej}^{\frac{3}{2}}}{2^{\frac{3}{2}}\pi(n-4)(n-5)^{\frac{1}{2}} DE_{\rm ej}^\frac{1}{2}}.
\end{equation}
After $M_{\rm ej,sh}=m_{\rm ej}$, the shock behavior follows the following EOM (hereafter `phase B'):
\begin{equation}
     (4\pi D r_{\rm sh,B}+m_{\rm ej})\frac{dv_{\rm sh,B}}{dt}
    =-4\pi Dv_{\rm sh,B}^2.
\end{equation}
In phase A, a self-simalar solution exists, which is identical to that of \citet{1982ApJ...259..302C}:
\begin{align}
    &r_{\rm sh,A}(t)=\left[\frac{2A}{D(n-4)(n-3)}\right]^{\frac{1}{n-2}}t^{\frac{n-3}{n-2}}, \label{app:eq:rshA}\\
    &v_{\rm sh,A}(t)=\frac{n-3}{n-2}\left[\frac{2A}{D(n-4)(n-3)}\right]^{\frac{1}{n-2}}t^{\frac{-1}{n-2}}.  \label{app:eq:vshA}
\end{align}
In phase B, there is no self-similar solution. With the initial conditions $r_{\rm sh,B,0}=r_{\rm sh,B}(t_{\rm trans})=r_{\rm sh,A}(t_{\rm trans})$ and $v_{\rm sh,B,0}=v_{\rm sh,B}(t_{\rm trans})=v_{\rm sh,A}(t_{\rm trans})$, we obtain the following analytical solutions:
\begin{align}
    &r_{\rm sh,B}(t)=-\frac{m_{\rm ej}}{4\pi D}+\sqrt{\left(r_{\rm sh,B,0}+\frac{m_{\rm ej}}{4\pi D}\right)^2+2v_{\rm sh,B,0}\left(r_{\rm sh,B,0}+\frac{m_{\rm ej}}{4\pi D}\right)(t-t_{\rm trans})},\label{app:eq:rshB}\\
    &v_{\rm sh,B}(t)=\frac{v_{\rm sh,B,0}\left(r_{\rm sh,B,0}+\frac{m_{\rm ej}}{4\pi D}\right)}{\sqrt{\left(r_{\rm sh,B,0}+\frac{m_{\rm ej}}{4\pi D}\right)^2+2v_{\rm sh,B,0}\left(r_{\rm sh,B,0}+\frac{m_{\rm ej}}{4\pi D}\right)(t-t_{\rm trans})}}~.\label{app:eq:vshB}
\end{align}
Eqs. \ref{app:eq:rshA} and \ref{app:eq:vshA} offer temporal evolution of $r_{\rm sh}\propto t^{\frac{6}{7}}$ and $v_{\rm sh}\propto t^{-\frac{1}{7}}$, repectively, for $n=9$ as demonstrated by the $m_{\rm ej}=1~M_{\odot}$ model in Fig. \ref{fig:model_general}.
Taking the limit as $t\rightarrow\infty$, the time dependences in Eqs. \ref{app:eq:rshB} and \ref{app:eq:vshB} asymptotically approach $t^{\frac{1}{2}}$ an $t^{-\frac{1}{2}}$, repectively. The models with $m_{\rm ej}=10^{-4}~\text{and}~10^{-2}~M_{\odot}$ in Fig. \ref{fig:model_general} exhibit these late-time behaviors.\par
We futher provide an analytical expression for the kinetic energy dissipation rate described by eq. \ref{eq:dekindt}. In phase A, it is expressed as follows:
\begin{equation}
    \frac{dE_{\rm kin,A}}{dt}=
    2\pi A\frac{(n-3)^{n-5}(-4n+11)}{(n-2)^{n-2}v_{\rm sh,A}^{n-5}t}
    + 2\pi D\frac{n-5}{n-2}v_{\rm sh,A}^3
    \propto t^{-\frac{3}{n-2}}.
\end{equation}
Thus, $H(t)\propto t^{-\frac{3}{7}}$ in case of $n=9$ adopted in the present study.
In phase B, it is expressed as:
\begin{equation}
    \frac{dE_{\rm kin,B}}{dt}
    =2\pi Dv_{\rm sh,B}^3
    +[m_{\rm ej}+4\pi Dr_{\rm sh,B}]v_{\rm sh,B}\frac{dv_{\rm sh,B}}{dt}\xrightarrow[m_{\rm ej}\ll4\pi Dr_{\rm sh,B}]{}\frac{dE_{\rm kin,B}}{dt}\propto t^{-\frac{3}{2}},
\end{equation}
where we take the limit where $m_{\rm ej}$ can be neglected at the rightmost side. Consequently, this approaches an asymptotic scaling of $H(t)\propto t^{-\frac{3}{2}}$.
These analytical scalings demonstrate the robustness of the bolometric LC behaviors presented in Fig. \ref{fig:model_general} and discussed in Section \ref{sec:general}.

\section{SN 2022\lowercase{pda}}\label{app:sec:sn2022pda}
\renewcommand{\thefigure}{A}
\setcounter{figure}{0}
\subsection{Forced photometry for SN 2022\lowercase{pda} and its precursor}\label{app:subsec:forced_photo}
SN 2022pda was initially classified as an SN Ibn by \citet{2022TNSAN.198....1F}, based on the presence of narrow He lines in its optical spectrum. \citet{2026ApJ..1004L..37C} recently presented a detailed photometric and spectroscopic analysis of this object, showing that SN 2022pda is better described as a transitional Type Ibn/IIn event, with both H and He emission features. They also reported pre-explosion variability lasting for $\sim 70$ days, prior to the rapid rise associated with the main SN explosion.
To obtain comprehensive LCs, we performed forced photometry by utilizing ZTF forced-photometry service \citep[][]{2019PASP..131a8003M}.
We extracted apparent magnitude LCs (Fig. \ref{fig:bbfit_sn2022pda}) comprising $5\sigma$ detections and $5\sigma$ upperlimits based on the following criteria; the processing summary/QA bits for sci image \texttt{infobitssci} variable equals 0, the difference-image quality filtering \texttt{diffimgstatus} equals 1, and the per-epoch processing status codes \texttt{procstatus} variable equals 0\footnote{https://irsa.ipac.caltech.edu/data/ZTF/docs/forcedphot.pdf \citep[see also][]{2024ApJ...969...57S}.}.

\subsection{Black body fitting for SN 2022pda}\label{app:subsec:bbfit}
\begin{figure}[t]
        \centering
        \includegraphics[keepaspectratio, scale=0.6]{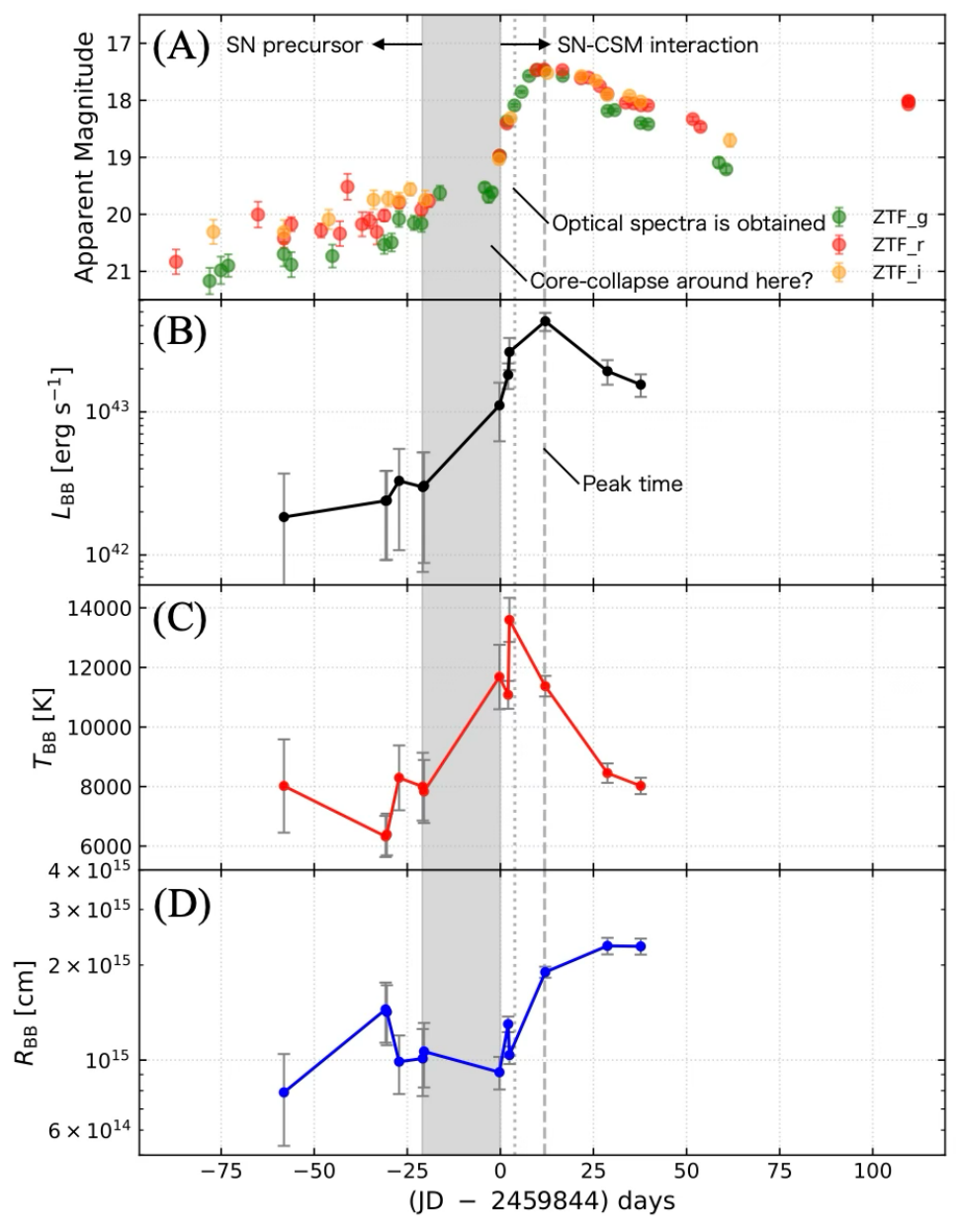}
            \caption{Panel (A): Apparent magnitude light curves of SN 2022pda and its precursor. Panels (B), (C), and (D): Temporal evolution of the best-fit blackbody luminosity, temperature, and radius, respectively.
           \label{fig:bbfit_sn2022pda}}
    \end{figure}

Assuming a distance modulus of $37.02$ following \citet{2022TNSAN.198....1F}, the absolute-magnitude multi-band LCs are presented in Figs. \ref{fig:Ibn_precursor} and \ref{fig:comparison}. To estimate the extinction, we adopt $E(B-V)_{\rm host}=0.06$ \citep[estimated by Na I D for its host galaxy;][]{2026ApJ..1004L..37C} and $E(B-V)_{\rm MW}=0.022$ for our galaxy \citep[][]{2011ApJ...737..103S}, together with $R_V=3.1$. Fig. \ref{fig:bbfit_sn2022pda} shows the black body parameters derived for epochs where observations in three bands ($g,~r$ and $i$ bands) are available within a $\pm$1.5-days window. During the epoch $(\mathrm{JD}-2459844)\simeq-90\text{--}0$ days, the bolometic lumionosity remained relatively stable at $L_{\rm BB}\simeq 2\times 10^{42}~\rm erg~s^{-1}$, with a black body radius of $R_{\rm BB}\simeq10^{15}~\rm cm$ and a black body temperature of $T_{\rm BB}\simeq6000\text{--}8000~\rm K$. Following this plateu, the luminosity rapidly increased, reaching $L_{\rm BB}\simeq5\times10^{43}~\rm erg~s^{-1}$ by $(\mathrm{JD}-2459844)\simeq 10$ days at the peak luminosity. During this rapid rise, $T_{\rm BB}$ peaked at $14000~\rm K$, and $R_{\rm BB}$ expanded from $10^{15}~\rm cm$ to $2\times10^{15}~\rm cm$. Subsequently, the luminosity remained $L_{\rm BB}\gsim 10^{43}~\rm erg~s^{-1}$ for $\sim50~\rm days$, while $T_{\rm BB}$ cooled to $8000~\rm K$ and $R_{\rm BB}$ stayed roughly constant at $2\times10^{15}~\rm cm$. 
\par
A first optical spectrum resembling those of typical SNe Ibn/IIn was obtained at JD=2459848\citep[2022-09-25 08:57:28 UT;][]{2022TNSCR2789....1F} when the LC was rapidly increasing. Thus, this rapid rise likely marked the emergence of the SN, suggesting the explosion date around $(\mathrm{JD}-2459844)=-20\text{--}0$ days. 
In summary, the transient observed between $(\mathrm{JD}-2459844)\sim-90\text{--}-20$ days is reffered to as an SN-precursor. 

\subsection{CSM densities of SN 2022pda and the other objects}\label{app:subsec:csmmass}
Assuming that the CSM density profile at CC follows eq. \ref{eq:csm}, the rise time $t_{\rm rise,SN}$ of the SN LC is expected to be comparable to the diffusion time of the interacting CSM. Hence, the CSM density is expressed as $\frac{ct_{\rm rise,SN}}{\kappa}$, where $\kappa$ is the opacity of the CSM. For SN 2022pda, the $t_{\rm rise,SN}$ is $\simeq20$ days. Considering the uncertainty in the ionization state, we adopt $\kappa=0.1\rm \text{--}0.2~cm^2~g^{-1}$  here, and thus its CSM density scale are $D\simeq 3\text{--}5\times 10^{17}~\rm g~cm^{-1}$. At the peak epoch $\simeq20~\rm days$, the shock could be located at $\simeq 2\times10^{15}~\rm cm$, implying a swept up CSM mass of $\simeq6~M_{\odot}$ with $D=5\times 10^{17}~\rm g~cm^{-1}$.\par

Applying the same method to SNe 2019uo, 2021foa and 2025kzr \citep[$t_{\rm rise,SN}\simeq9,~15~\text{and}~6$ days, respectively;][]{2020ApJ...889..170G,2024ApJ...977..152F,2026A&A...714A..86D}, We obtain $D\simeq 1\text{--}4\times 10^{17}~\rm g~cm^{-1}$, implying a swept-up CSM mass of a few$\times 0.1\text{--}1~M_{\odot}$ by their peak epochs.

\section{robustness of the fitting parameters}\label{app:sec:fit_param}
\renewcommand{\thefigure}{B}
\setcounter{figure}{0}
The left panels of Fig. \ref{fig:param_color} illustrate the peak absolute magnitude in the $r-$band, for the eruption ejecta-CSM interaction across a broad paremeter space of ejecta properties, assuming the range of the CSM densities plausible for SNe Ibn. The precursor is brighter for higher velocities, because the higher velocities lead to more rapid energy dissipation rates. Even the faintest observed precursor (SN 2019uo: $-13\rm ~abs. mag$) requires the average velocity exceeding $\sim 1000~\rm km~s^{-1}$. Thus, based solely on the absolute magnitudes of the precursors, we can robustly conclude, under the eruption ejecta-CSM interaction scenario, that the progenitors must be compact and massive stars, such as W-R stars, irrespective of some degeneracy between the ejecta parameters and the CSM density.
\par
Furthermore, incorporating the duration of the precursors imposes strict constraints on the CSM density, which can be used to solve the degeneracy in the model parameters. As shown in the right panels of Fig. \ref{fig:param_color}, for a given ejecta model, a more dense CSM produces a longer photospheric phase due to the highly efficient dissipation of the kinetic energy. We find that $D=10^{16}~\rm g~cm^{-1}$ can not reproduce the typical duration of $\simeq 20~\rm days$, which are observationally established for SN Ibn precursors Fig. \ref{fig:comparison}. For the precursors of SNe 2006jc, 2019uo, 2021foa and 2025kzr, $D=10^{17}~\rm g~cm^{-1}$ are preferred to reproduce the durations of $\simeq 10~\text{--}30\rm days$. $D\simeq10^{18}~\rm g~cm^{-1}$ leading the duration of $\simeq100~\rm days$ is necessary to explain the precursor of SN 2022pda. Consequently, by simultaneously matching the overall shapes of the LCs (including upper limits), we derived the well-constrained fitting parameters presented in Fig. \ref{fig:comparison}. Therefore, we conclude that there is no significant degeneracy in our fitting parameters that could alter the primary conclusions of this study.

\begin{figure}[t]
    \centering
    \begin{minipage}[b]{0.48\linewidth}
        \centering
        \includegraphics[keepaspectratio, width=\linewidth]{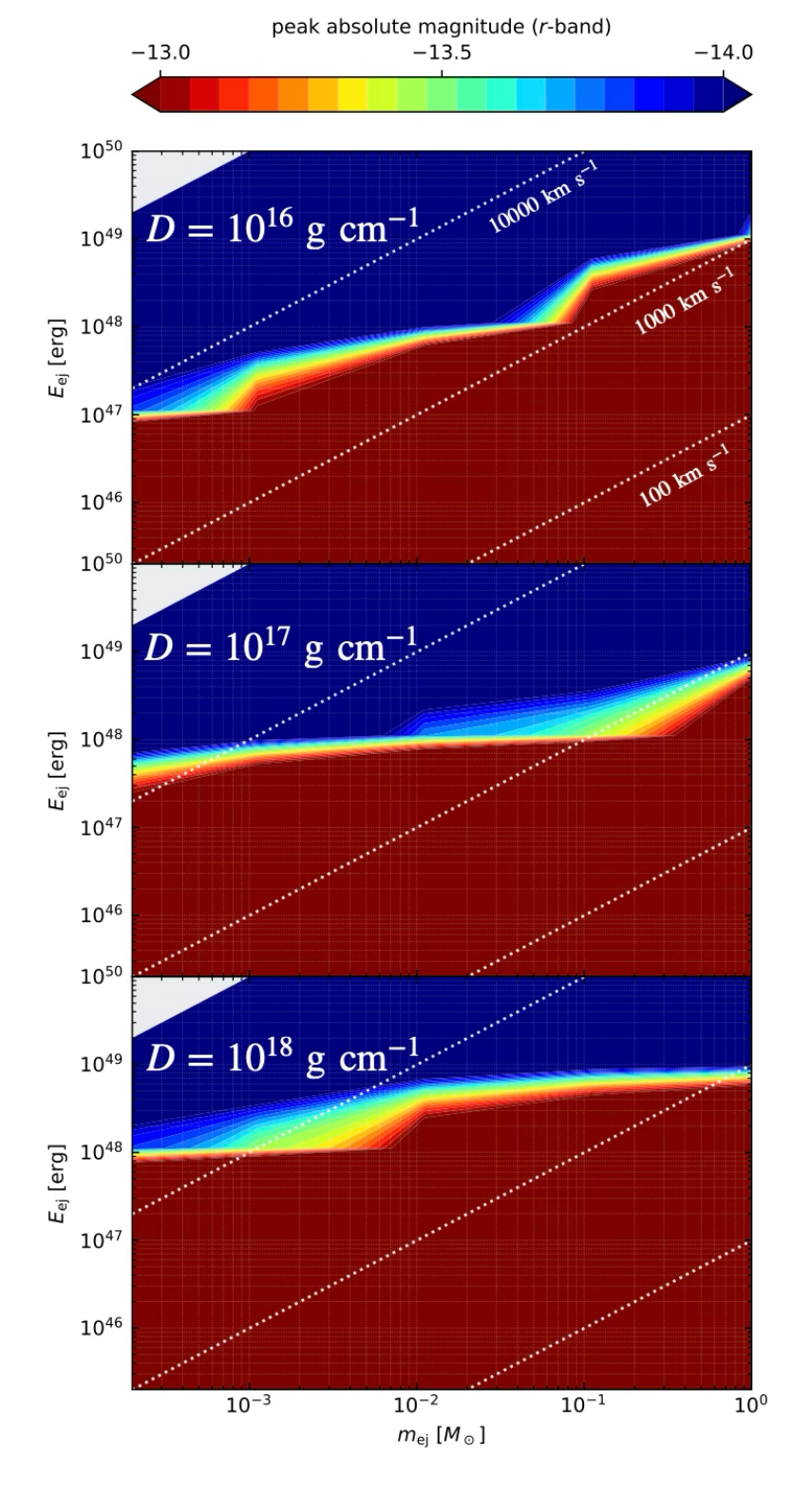}
    \end{minipage}
    \hfill 
    \begin{minipage}[b]{0.48\linewidth}
        \centering
        \includegraphics[keepaspectratio, width=\linewidth]{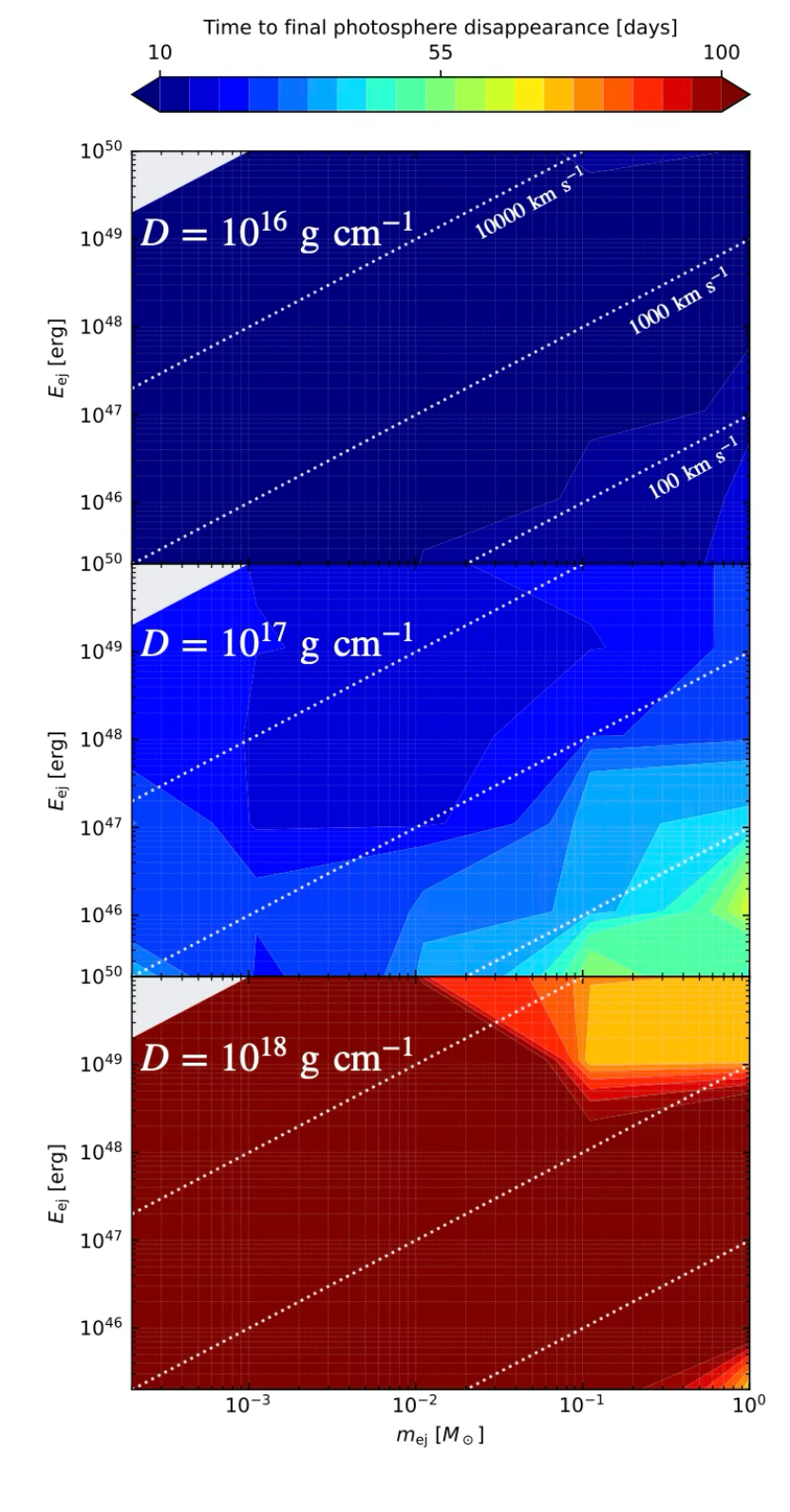} 
    \end{minipage}
    \caption{ Color maps showing the peak absolute magnitude in the $r$-band (left panels) and the duration of the photospheric phase (right panels) across the ejecta parameter space for given CSM densities. To highlight the key parameter regions, the color bars are saturated at $-13~\text{to}~-14\ \rm abs. mag$ and $10~\text{to}~100\ \rm days$, respectively.
    }
    \label{fig:param_color}
\end{figure}
    
\section*{acknowledgments}
The authors thank Daichi Tsuna, Javier Silva Farfán, and Yuki Takei for valuable discussion.
Y.I. acknowledges financial support from Grant-in-Aid for the Japan Society for the Promotion of Science (JSPS) Fellows (JP25KJ1472). 
KM acknowledges support from the JSPS KAKENHI grant (JP24KK0070, JP24K00682, and JP23H04894). 
The ZTF forced-photometry service was funded under the Heising-Simons Foundation grant 12540303 (PI: Graham).

\bibliography{sample631}{}
\bibliographystyle{aasjournal}

\end{document}